\documentclass[10pt,twocolumn,a4paper]{article}

\usepackage[a4paper,margin=1.8cm]{geometry}
\usepackage[T1]{fontenc}
\usepackage[utf8]{inputenc}
\usepackage{newtxtext}
\usepackage{amsmath,amssymb}
\usepackage{newtxmath}
\usepackage{bm}
\usepackage{microtype}
\usepackage{xcolor}
\usepackage{siunitx}
\DeclareUnicodeCharacter{2011}{\nobreakdash-}
\DeclareUnicodeCharacter{FB00}{ff}

\usepackage{graphicx}
\usepackage{booktabs}
\usepackage{tabularx}
\usepackage{adjustbox}
\usepackage{float}
\usepackage[font=footnotesize]{caption}
\usepackage{subcaption}
\usepackage{authblk}

\usepackage[numbers,sort&compress]{natbib}
\usepackage[hidelinks]{hyperref}

\newenvironment{wideabstract}
{\begin{center}\begin{minipage}{0.92\textwidth}\small\noindent\textbf{Abstract}\par\vspace{0.45em}}
{\end{minipage}\end{center}\vspace{0.6em}}

\newcommand{\widekeywords}[1]{%
\begin{center}\begin{minipage}{0.92\textwidth}\small\noindent\textbf{Keywords:} #1\end{minipage}\end{center}\vspace{1.0em}}

\title{\textbf{Growth-temperature control of phonon transport in scandium nitride thin films beyond finite-size effects}}

\author[1,2\textdagger]{P.~Emtenani}
\author[3\textdagger]{J.~A.~Haibeh}
\author[1,2\textdagger]{S.~A.~Bhat}
\author[2]{M.~Metschl}
\author[2]{F.~Nippert}
\author[1]{D.~V.~Dinh}
\author[5]{Q.~Song}
\author[1]{M.~G.~Ruiz}
\author[1]{J.~Lähnemann}
\author[1]{J.~Rose}
\author[4]{T.~Wagner}
\author[4]{I.~Häusler}
\author[2,4]{H.~Çelik}
\author[4]{C.~T.~Koch}
\author[2]{G.~Koblmüller}
\author[2]{C.~Thomsen}
\author[3,6*]{S.~Huberman}
\author[1,2*]{M.~R.~Wagner}

\affil[1]{Paul-Drude-Institut f\"ur Festk\"orperelektronik (PDI), 10117 Berlin, Germany}
\affil[2]{Institute of Physics and Astronomy, Technische Universit\"at Berlin, 10623 Berlin, Germany}
\affil[3]{Department of Chemical Engineering, McGill University, Montr\'eal, QC H3A 0C5, Canada}
\affil[4]{Department of Physics, Humboldt Universität zu Berlin, 12489 Berlin, Germany}
\affil[5]{Department of Chemistry and Chemical Biology, Harvard University, Cambridge, MA 02138, USA}
\affil[6]{Department of Physics, McGill University, Montr\'eal, QC H3A 0C5, Canada}

\date{} %

\begin{document}
\twocolumn[
\maketitle
\begin{wideabstract}

Controlling phonon-mediated heat transport in semiconductor
thin films requires understanding the interplay between
finite dimensions and microstructural disorder. In scandium
nitride, reported thermal conductivities vary widely even
at comparable thicknesses. We combine temperature-dependent
time-domain thermoreflectance, first-principles coupled
electron--phonon Boltzmann transport calculations and
electron microscopy to distinguish these effects. For films
grown at 1000\,$^\circ$C, room-temperature cross-plane
thermal conductivity increases from 13.8 to
24.6~W\,m$^{-1}$\,K$^{-1}$ as thickness increases from
200 to 500~nm. Calculations attribute less than one third
of this increase to surface scattering, indicating a
thickness-dependent microstructural contribution. Lowering
the growth temperature to 200\,$^\circ$C reduces thermal
conductivity nearly sevenfold to
1.5~W\,m$^{-1}$\,K$^{-1}$ despite increasing film thickness.
Electron microscopy reveals misoriented crystalline columns
4--6~nm wide, consistent with enhanced phonon scattering
at internal boundaries. Here, we show that growth-controlled
microstructure governs thermal transport beyond finite-size
effects, helping explain the wide variation in reported
conductivities.

\end{wideabstract}

\widekeywords{Scandium nitride (ScN); thermal conductivity; TDTR;
thin films; phonon scattering; DFT; Boltzmann transport;
size-dependent thermal transport; microstructural disorder \\
Email Address: wagner@pdi-berlin.de\\
Email Address: samuel.huberman@mcgill.ca\\
\small$^\dagger$These authors contributed equally to this work.}

]

\section{Introduction}

Scandium nitride (ScN) is a rocksalt group-III$_\mathrm{B}$ transition-metal nitride semiconductor that has attracted growing interest as a robust platform for electronic and thermoelectric applications. It combines the chemical and thermal stability characteristic of transition-metal nitrides with a high melting temperature exceeding 2600~$^\circ$C, mechanical hardness of approximately 21–23\,GPa, and favorable electronic transport properties \cite{Gall1998,Stampfl2001,Biswas2019,Rao2020,dinh_pra_2024}. Unlike conventional wurtzite III-nitrides such as GaN, AlN, and InN, ScN crystallizes in a cubic NaCl-type structure with octahedral coordination. This distinct crystal structure gives rise to a characteristic electronic band structure, featuring an indirect band gap of approximately 0.9–1.2 eV, a direct optical transition near 2.0\,eV at the $X$ point \cite{Lambrecht2000,Qteish2006,Saha2013,Biswas2019,Rao2020,Dinh2023}, and higher-energy direct transitions at the $\Gamma$ point \cite{Deng2015Jan,Cetnar2018Nov,Mu2021Aug,Dinh2023}. Together with its favorable carrier transport characteristics, these properties make ScN a promising material for a range of emerging thin-film technologies. In particular, its potential for thermoelectric applications has been demonstrated through exceptionally large near-room-temperature Seebeck coefficients \cite{Kerdsongpanya2011,Burmistrova2013,Saha2018,Rao2020,Karanje2026}. ScN has also enabled the development of epitaxial rocksalt nitride metal/semiconductor superlattices \cite{Rawat2009,Garbrecht2016,Saha2018} and attracted interest for integration into nitride heterostructures, including as interlayers or buffer layers in GaN-based device stacks \cite{Moram2007,Moram2010,Rao2020}. More recently, its potential has been explored in infrared plasmonic, phonon-polaritonic, and optoelectronic neuromorphic devices \cite{Maurya2022,Rao2023}. Across these diverse thin-film architectures, understanding phonon-mediated heat transport is essential, as it directly influences device efficiency, heat dissipation, thermal stability, and long-term reliability \cite{Rao2020,Rawat2009,Garbrecht2016}.

A predictive understanding of heat transport in ScN thin films requires identifying the scattering channels that limit the motion of heat-carrying phonons. In crystalline ScN, the lattice thermal conductivity is primarily governed by intrinsic anharmonic phonon–phonon scattering. However, carrier-mediated phonon–electron scattering may also become relevant, as ScN thin films commonly exhibit high electron concentrations due to donor-like oxygen incorporation at nitrogen sites and related native defects \cite{Burmistrova2013,Saha2013,AlAtabi2020,Rao2020}. In sub-micrometer films, these intrinsic and carrier-mediated processes are further combined with extrinsic scattering from surfaces, interfaces, and microstructural disorder. When phonon mean free paths become comparable to the film thickness, boundary scattering suppresses long mean-free-path phonons and can reshape both the magnitude and temperature dependence of the thermal conductivity, $\kappa(T)$. Separating phonon--phonon, phonon--electron, boundary, and disorder-related scattering is therefore essential for establishing a microscopic picture of thermal transport in ScN films.

The thermal conductivity of ScN has been investigated both theoretically and experimentally in bulk crystals and thin films using a range of techniques, motivated by the need to understand and engineer phonon-mediated heat transport in device-relevant ScN architectures. Reported room-temperature values span a wide range, from below 10~W\,m$^{-1}$\,K$^{-1}$ in thin-film or defect-engineered ScN-based materials to above 50~W\,m$^{-1}$\,K$^{-1}$ in bulk-like samples~\cite{Saha2010, Burmistrova2013, tureson_reduction_2017, Kerdsongpanya2017, uchiyama_phonon_2018,AlAtabi2020, Rao2020, burcea_influence_2022}. For applications such as energy conversion, thermoelectrics, and thermal management, several studies have therefore sought to tailor thermal transport by introducing additional phonon-scattering mechanisms through alloying, defect engineering, ion implantation, and thin-film nanostructuring, while aiming to preserve the functional electronic properties of ScN \cite{Saha2018,more-chevalier_enhancing_2025,tureson_reduction_2017, Bouteiller2025, burcea_influence_2022}. In thin films, reducing the film thickness provides another route to suppress long mean-free-path phonons through boundary scattering. However, substantial variations in $\kappa$ are reported even for films with nominally similar thickness \cite{Burmistrova2013,Saha2018,Rao2020}, indicating that thickness-dependent boundary scattering alone cannot explain the full range of observed thermal conductivities. This pronounced spread points to additional extrinsic limitations, including carrier scattering, interfaces, impurities, defects, and structural disorder, and raises the question of how growth conditions themselves control thermal transport in ScN thin films.

In this work, we systematically investigate phonon-mediated heat transport in ScN thin films grown by plasma-assisted molecular beam epitaxy (PAMBE) on Al$_2$O$_3$(0001) by combining temperature-dependent time-domain thermoreflectance and electron microscopy with first-principles phonon calculations and Boltzmann transport modeling. To distinguish finite-size effects from growth-induced disorder, we study two complementary sample sets: a thickness series in which the film thickness is varied while the growth temperature is kept fixed at $T_G = 1000~^\circ$C, and a growth-temperature series in which $T_G$ is systematically varied to isolate how growth-controlled microstructure modifies thermal transport beyond thickness alone. For the thickness series, the experimental thermal conductivities are compared with different BTE scattering scenarios, starting from intrinsic anharmonic phonon--phonon, phonon--electron, and boundary scattering and subsequently including substitution-induced mass-disorder scattering. This approach allows the deviation from bulk-like phonon transport to be traced to specific microscopic scattering channels. The combined analysis reveals that boundary scattering at the film surfaces accounts for only a minor part of the measured thickness dependence, which is instead dominated by a thickness-dependent microstructural length, and that substitutional mass disorder at realistic oxygen concentrations is negligible, while the growth-temperature series demonstrates that microstructural disorder can dominate over the thermal conductivity variation expected from thickness alone. Our results establish a processing--structure--transport framework for understanding and controlling thermal conductivity in ScN films.

\section{Results and Discussion}

The measured cross-plane thermal conductivity is analyzed as a function
of film thickness, temperature, and growth-induced microstructure. For
the thickness series grown at
$T_\mathrm{G}=1000\,^{\circ}\mathrm{C}$, the
temperature-dependent $\kappa(T)$ data reveal a pronounced thickness dependence. These
experimental trends are compared with first-principles Boltzmann
transport calculations to identify the relevant intrinsic and extrinsic
scattering channels. The growth-temperature series is then used to
assess how growth-induced structural disorder modifies thermal transport
beyond the effect of film thickness alone.

The two complementary sample series were selected to distinguish
thickness-driven suppression of long-mean-free-path phonons from the
effects of growth-induced structural disorder. Detailed growth
conditions, structural-characterization procedures, TDTR analysis, and
first-principles transport calculations are described in the Methods
section.

\begin{figure*}[t]
    \centering
    \includegraphics[width=1\textwidth]{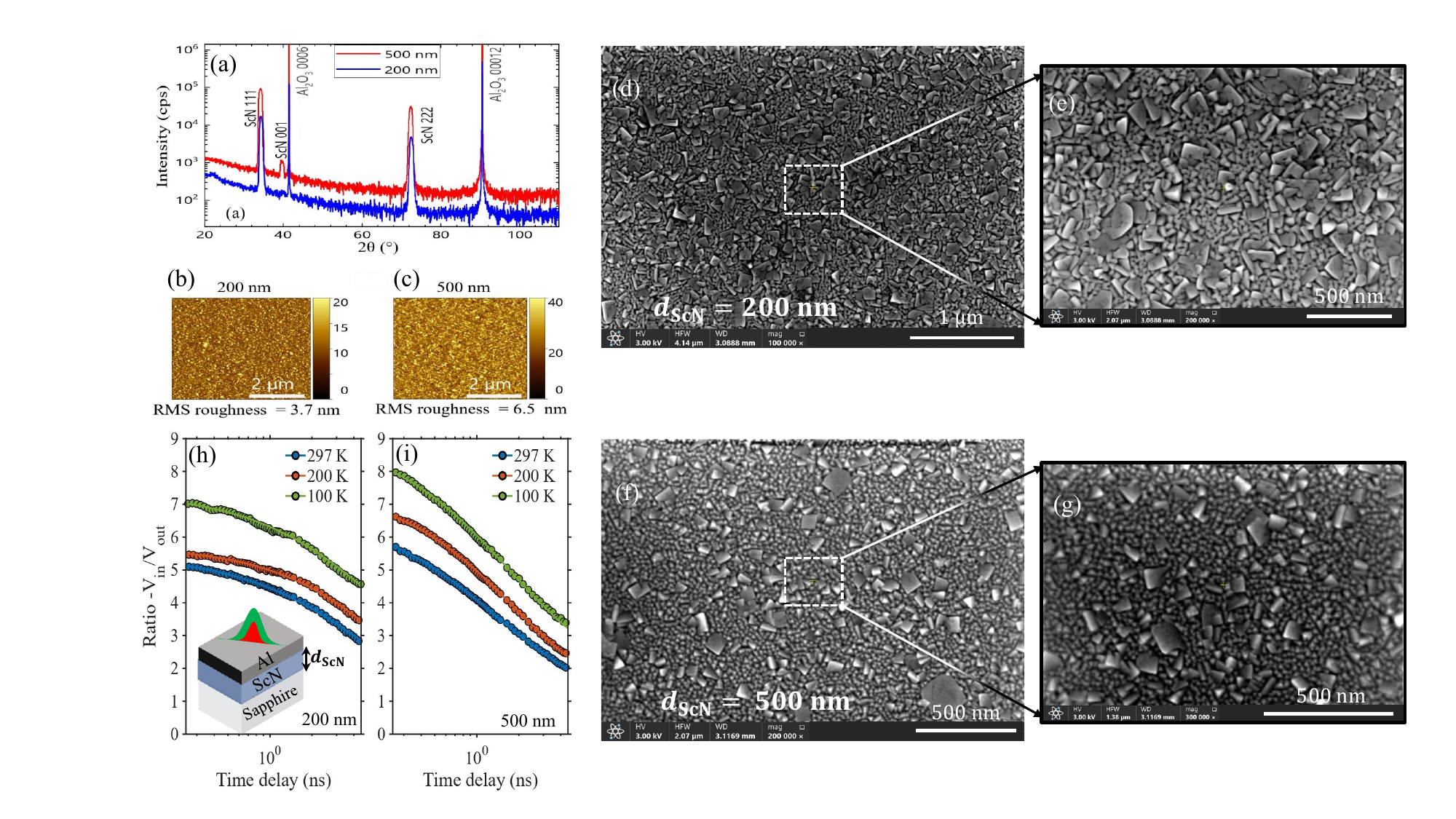}
    \caption{ \textbf{(a)} Symmetric $2\theta$--$\omega$ X-ray
    diffraction patterns of the 200 and 500~nm ScN films.  \textbf{(b,c)} Atomic force microscopy (AFM) surface topographs of the 200 and
    500~nm films, respectively, with corresponding root-mean-square
    (RMS) roughness values of 3.7 and 6.5~nm. 
    Structural and surface characterization of ScN
    thin films grown on Al$_2$O$_3$(0001) at
    $T_\mathrm{G}=1000\,^{\circ}\mathrm{C}$. High-resolution scanning electron microscopy (HR-SEM) images showing the variation in grain sizes for the two different thicknesses of \textbf{(d,e)} 200 nm (with magnified region in (e)) and \textbf{(f,g)} 500 nm (with magnified region in (g)). 
   Temperature-dependent TDTR decay curves depicting the ratio of in-phase ($V_{in}$) and out-of-phase ($V_{out}$) signal for ScN thickness ($d_{ScN}$) of  \textbf{(h)} 200 nm and \textbf{(i)} 500 nm.  Inset in (h) shows ScN sample structure under pump/probe irradiation. }
    \label{fig:structural_characterization}
\end{figure*}

\subsection{Thickness-Dependent Thermal Conductivity}

Figure~1(a--g) summarizes the complementary structural and morphological
characterization of the 200 and 500~nm ScN films. Both films retain a
dominant ScN(111) texture, while the full width at half maximum (FWHM) of the
ScN(111) X-ray rocking curve changes only slightly from \(0.729^\circ\)
for the 200~nm film to \(0.693^\circ\) for the 500~nm film. This indicates
only a modest narrowing of the mosaic spread of the dominant ScN(111)
population with increasing thickness. At the same time, the
root-mean-square surface roughness increases from approximately 3.7 to
6.5~nm. A comparable thickness-dependent roughening has been reported
for N-rich PAMBE-grown ScN and attributed to the development of a
three-dimensional growth morphology
\cite{duc_acs_aem_2025}.

\begin{figure*}[!t]
    \centering
    \includegraphics[width=0.85\textwidth]{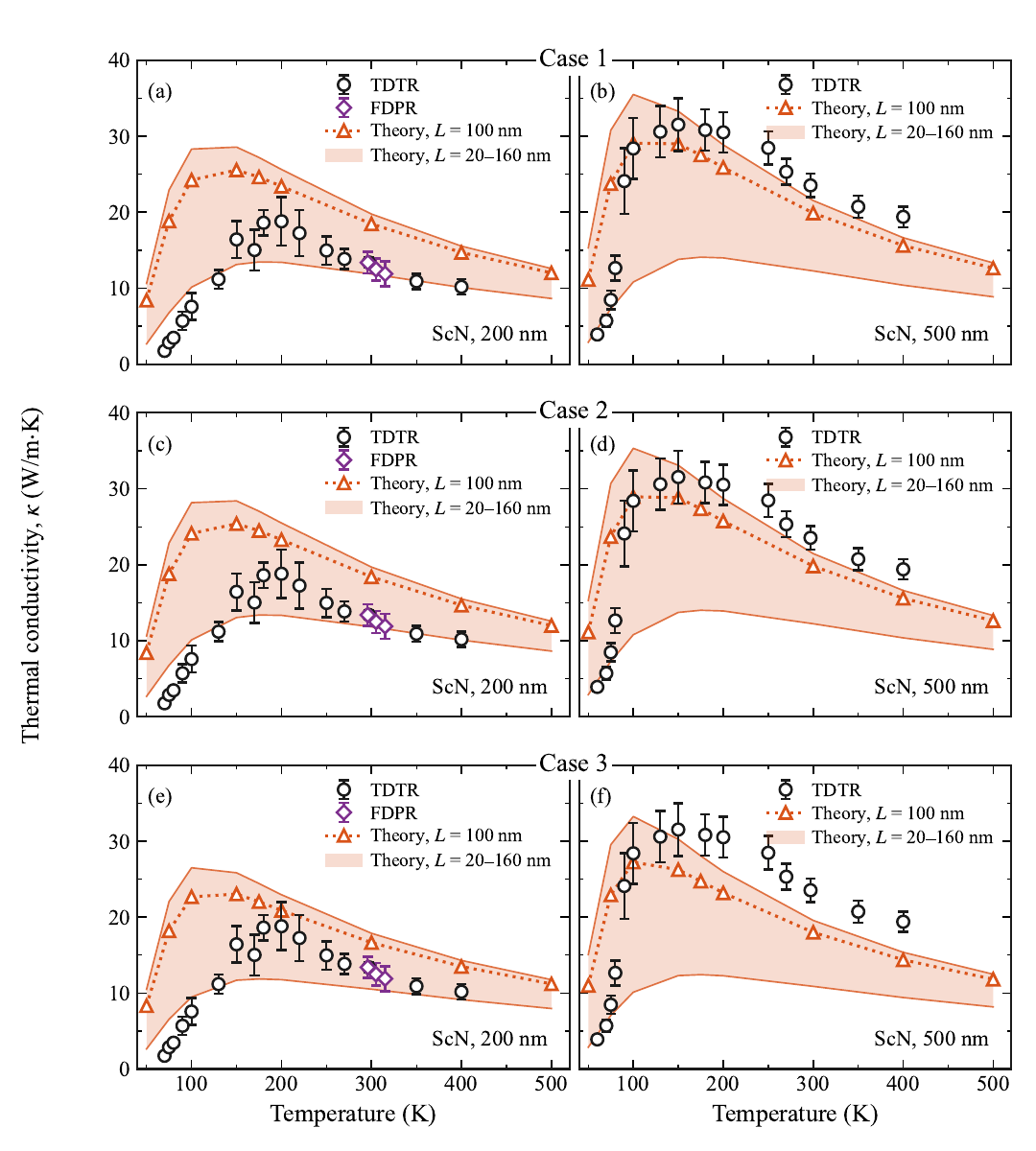}
    \caption{Temperature-dependent cross-plane thermal conductivity of the
    \textbf{(a,c,e)} 200~nm and \textbf{(b,d,f)} 500~nm ScN films.
    \textbf{(a,b)} Calculations including intrinsic phonon--phonon,
    phonon--electron, and effective boundary scattering.
    \textbf{(c,d)} The same scattering mechanisms with additional
    O-on-N substitutional mass-disorder scattering at
    \(1.0\times10^{20}~\mathrm{cm}^{-3}\).
    \textbf{(e,f)} The same scattering mechanisms with the substitution
    concentration increased to
    \(1.0\times10^{22}~\mathrm{cm}^{-3}\).
    Independent FDPR measurements of the 200~nm film are included and
    show good agreement with the TDTR results. All calculations include three- and four-phonon scattering. Triangles: effective boundary length $L=100$~nm. The orange band shows the range of thermal conductivity values calculated for $L$ varying from 20~nm (lower edge) to 160~nm (upper edge). The experimental error bars reflect the variation
obtained from repeated measurements at each of
several positions on the samples.}
    \label{fig:ScN_case2_3ph_4ph}
\end{figure*}

Figure~\ref{fig:ScN_case2_3ph_4ph} compares the experimental
temperature-dependent cross-plane thermal conductivities with a sequence
of theoretical scattering scenarios introduced to clarify the
mechanisms governing the observed thermal-transport behavior. A
pronounced thickness dependence is observed, with the thinner films
exhibiting systematically lower cross-plane thermal conductivity than
the thicker films. At room temperature, \(\kappa\) decreases from \(24.6~\mathrm{W\,m^{-1}\,K^{-1}}\) for the 500~nm film to
\(13.8~\mathrm{W\,m^{-1}\,K^{-1}}\) for the 200~nm film. %
Calculations for structurally perfect films, which differ from bulk ScN only through the thickness suppression of Eq.~\eqref{eq:suppression}, yield 22.8 and 25.7~W\,m$^{-1}$\,K$^{-1}$ at 300~K for 200 and 500~nm, respectively (Figure~S1). Boundary scattering at the film surfaces \cite{Casimir1938,Ziman1960,Majumdar1993} therefore predicts a ratio $\kappa_{500}/\kappa_{200}$ of only 1.13, compared with the measured 1.78, and accounts for less than one third of the measured increase. The measured thickness dependence thus requires an additional extrinsic scattering length that increases with film thickness. Within the boundary-length band of Figure~\ref{fig:ScN_case2_3ph_4ph}, the 200~nm film corresponds to $L\approx 40$~nm at room temperature, whereas the 500~nm film lies above the upper edge of $L=160$~nm. The coarsening of the surface grains with thickness
(Figure~1(d--g)) suggests that this length is set by
the lateral grain and domain size, which increases
with film thickness. Representative temperature-dependent TDTR signals
for both films are shown in Figure~1(h,i).

As the temperature is reduced from 400~K down to about 200~K, the
thermal conductivity of the 200 and 500~nm films initially increases
because intrinsic anharmonic phonon--phonon scattering becomes weaker,
allowing the phonon lifetimes and mean free paths to increase (see Section~2.2). At lower
temperatures, \(\kappa(T)\) exhibits a broad maximum or plateau, followed
by a decrease upon further cooling. This behavior is consistent with a
crossover in phonon-mediated thermal transport from a regime strongly
limited by intrinsic anharmonic scattering at elevated temperatures to
one increasingly limited by film boundaries and microstructural disorder
at lower temperatures.

\begin{table*}[!t]
\centering
\caption[Summary of the scattering scenarios used in the
phonon-transport calculations]{Summary of the scattering scenarios used in the
phonon-transport calculations.}
\label{tab:scn_scattering_scenarios}
\renewcommand{\arraystretch}{1.2}
\begin{tabularx}{\textwidth}{@{}lX@{}}
\toprule
Scenario & Included scattering mechanisms \\
\midrule

Case 1 &
Three-phonon, Four-phonon, phonon--electron, and effective boundary scattering
\\[2pt]

Case 2 &
Same mechanisms as Case~1, with additional O-on-N substitutional
mass-disorder scattering at
$1.0 \times 10^{20}\ \mathrm{cm^{-3}}$
\\[2pt]

Case 3 &
Same mechanisms as Case~1, with additional O-on-N substitutional
mass-disorder scattering at
$1.0 \times 10^{22}\ \mathrm{cm^{-3}}$
\\

\bottomrule
\end{tabularx}
\end{table*}

Table~\ref{tab:scn_scattering_scenarios} summarizes the theoretical scenarios. The first scenario, denoted as Case~1 in Figures~\ref{fig:ScN_case2_3ph_4ph}a and~\ref{fig:ScN_case2_3ph_4ph}b for 200 and 500~nm, respectively, includes intrinsic
three-phonon and four-phonon scattering, phonon--electron scattering, and effective
boundary scattering. This case therefore provides a reference that
accounts for the principal intrinsic, carrier-related, and finite-size
scattering mechanisms expected in ScN.

To examine whether substitutional disorder provides an additional
limitation, oxygen atoms occupying nitrogen sites are subsequently
included as mass-disorder scattering centers.
The inclusion of O-on-N substitution is particularly relevant for ScN because oxygen
incorporation can introduce donor-like defects and is commonly
associated with the high electron concentrations reported in ScN
materials. The lower substitution level in Case~2  produces a small
additional reduction relative to Case~1, whereas the stronger
substitutional-disorder contribution in Case~3  causes a more pronounced
suppression. Even this high level of mass disorder lowers the room-temperature conductivity by only about 10\,\% (Figure~\ref{fig:ScN_cumulative}). Substitutional oxygen at realistic concentrations therefore cannot account for the reduced conductivity of the films. 

The inclusion of four-phonon scattering in all three cases accounts for
the increasing importance of higher-order anharmonic processes at
elevated temperatures, where four-phonon scattering rates are expected
to increase more strongly with temperature than three-phonon scattering
rates. Upon cooling, anharmonic phonon--phonon scattering becomes
progressively weaker, while boundary and microstructure-related
scattering become relatively more important as the intrinsic phonon
lifetimes and mean free paths increase (see Figure~\ref{fig:ScN_phonon_lifetime}). This competition is reflected
in the broad maximum or plateau region and supports the interpretation
that the measured thermal conductivity is governed by the combined
influence of intrinsic anharmonicity, finite-size limitation, and
structural disorder.

An important observation is that the maximum is shifted toward higher temperature for the thinner film.
This trend is consistent with the shorter effective boundary length in the
200~nm film, which restricts the contribution of long-mean-free-path
phonons at a higher temperature than in the 500~nm film. A reduction of
the characteristic sample dimension is generally expected to suppress
the thermal-conductivity maximum and shift it toward higher temperature
as boundary scattering becomes important earlier upon cooling
\cite{Casimir1938,Ziman1960,Majumdar1993}.

Upon further cooling below the thermal-conductivity maximum, the lattice heat capacity and the population of
thermally excited phonons decrease strongly. 

Independent frequency-domain photoreflectance (FDPR) measurements of the bare 200~nm ScN film are also
included in Figures~\ref{fig:ScN_case2_3ph_4ph}a,~\ref{fig:ScN_case2_3ph_4ph}c, and~\ref{fig:ScN_case2_3ph_4ph}e and show good agreement
with the TDTR results. The consistency between the transducer-based TDTR
measurements and the transducer-free FDPR measurements provides an
independent comparison for the extracted thermal conductivity. The details about the FDPR setup are given in the Methods section.

\subsection{Microscopic Phonon-Scattering Mechanisms in ScN}

\begin{figure*}[!t]
    \centering
    \includegraphics[width=0.75\textwidth]{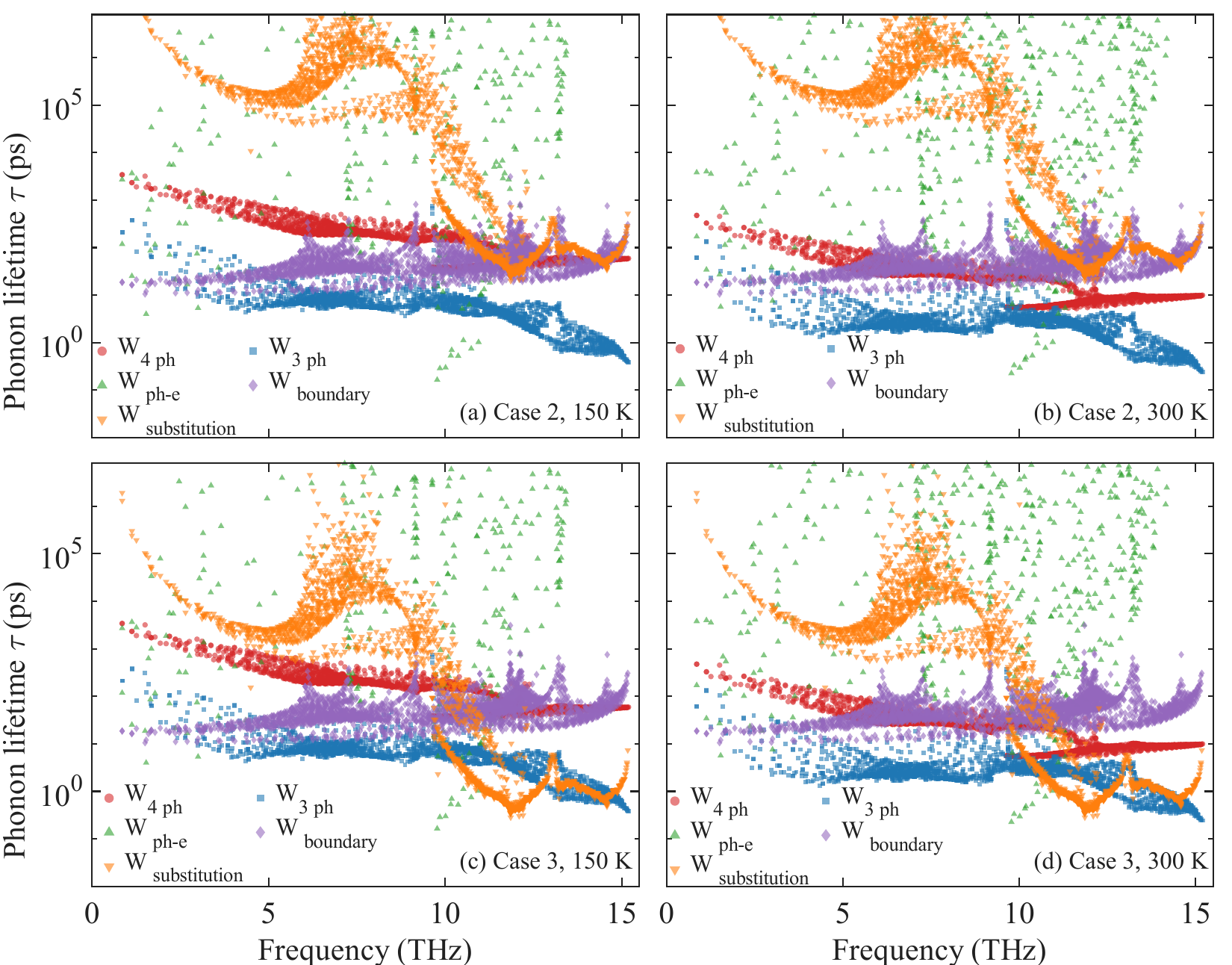}
    \caption{Mode-resolved phonon lifetimes (log scale) in ScN for the scattering
mechanisms considered in the transport calculations.
\textbf{(a,b)} Case~2 at 150 and 300~K, respectively, including
O-on-N substitutional mass-disorder scattering at
\(1.0\times10^{20}~\mathrm{cm}^{-3}\).
\textbf{(c,d)} Case~3 at 150 and 300~K, respectively, with the
substitution concentration increased to
\(1.0\times10^{22}~\mathrm{cm}^{-3}\).
The displayed phonon lifetimes are given by
$\tau_i = 1/W_i$, where $W_i$ denotes the scattering
rate associated with three-phonon, four-phonon,
phonon--electron, effective boundary, or
substitutional mass-disorder scattering.}
    \label{fig:ScN_phonon_lifetime}
\end{figure*}

\begin{figure*}[!t]
    \centering
    \includegraphics[width= 0.71\textwidth]{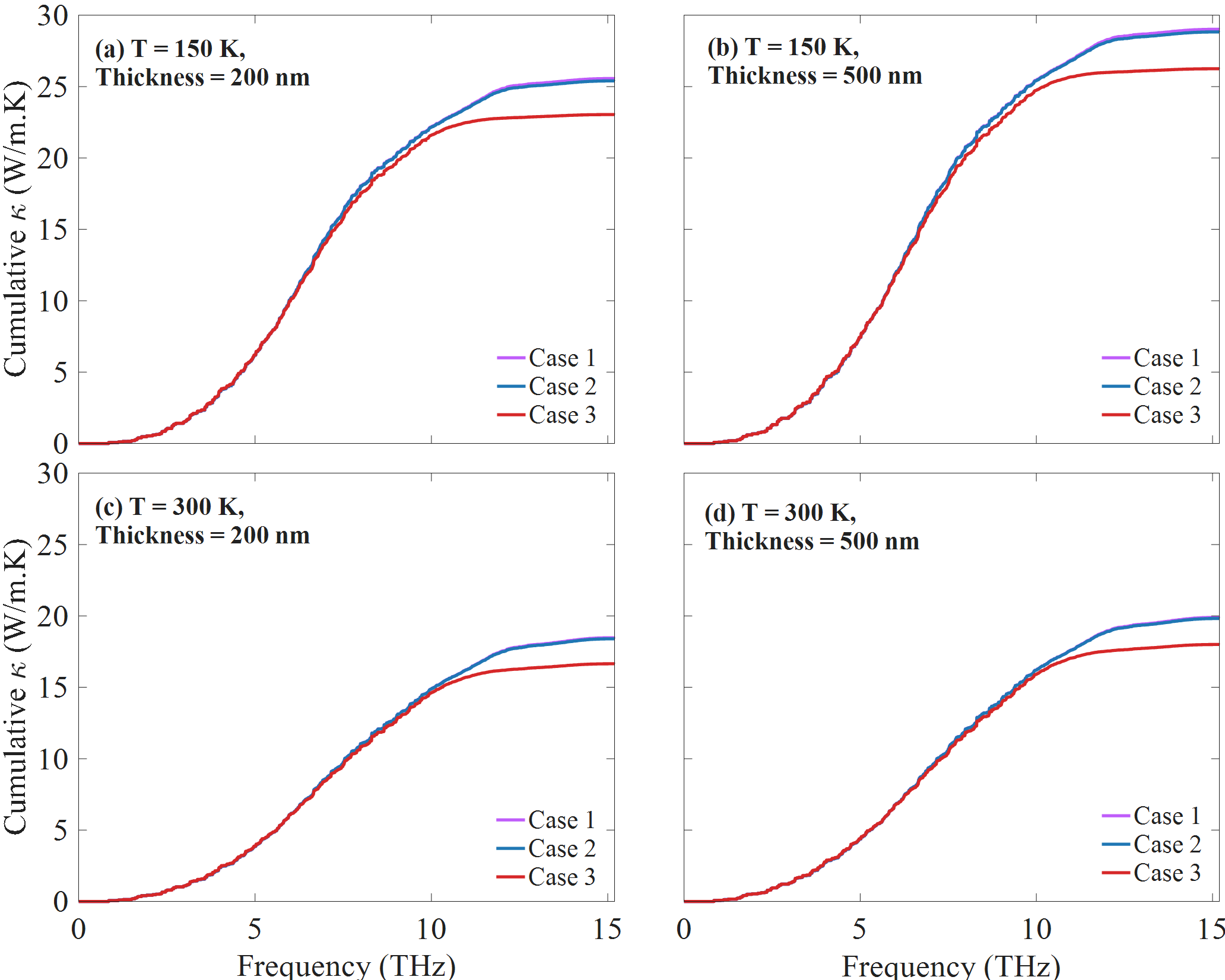}
    \caption{Cumulative cross-plane thermal conductivity of ScN as a
function of phonon frequency for the \textbf{(a,c)} 200~nm and
\textbf{(b,d)} 500~nm films at \textbf{(a,b)} 150~K and
\textbf{(c,d)} 300~K. Case~1 includes three-phonon, four-phonon,
phonon--electron, and effective boundary scattering. Cases~2 and
3 additionally include O-on-N substitutional mass-disorder
scattering at concentrations of
\(1.0\times10^{20}\) and
\(1.0\times10^{22}~\mathrm{cm^{-3}}\), respectively.}
    \label{fig:ScN_cumulative}
\end{figure*}

Figures~\ref{fig:ScN_phonon_lifetime} and
\ref{fig:ScN_cumulative} provide complementary mode-resolved views of
the calculated phonon transport. The lifetime spectra resolve the
frequency- and mode-dependent relaxation associated with the individual
scattering channels, whereas the cumulative thermal conductivity
incorporates the corresponding modal heat capacities, cross-plane group
velocities, and relaxation properties. 

From Figure~\ref{fig:ScN_phonon_lifetime}, the three-phonon lifetimes are among the shortest over a broad part of
the phonon spectrum and decrease further as the temperature increases
from 150 to 300~K. This reflects the increasing strength of intrinsic
anharmonic phonon--phonon scattering at elevated temperature and is
consistent with the experimental behavior in the higher-temperature
regime, where \(\kappa\) increases upon cooling as anharmonic scattering
weakens. This trend is also consistent with the approximately
inverse-temperature dependence expected when anharmonic
phonon--phonon scattering provides the dominant thermal resistance
\cite{Ziman1960,Callaway1959}.

The four-phonon lifetimes exhibit a pronounced temperature dependence.
At 150~K (Figures~\ref{fig:ScN_phonon_lifetime}a and~\ref{fig:ScN_phonon_lifetime}c), four-phonon scattering remains comparatively weak for many
modes, whereas at 300~K (Figures~\ref{fig:ScN_phonon_lifetime}b and~\ref{fig:ScN_phonon_lifetime}d), the lifetimes decrease substantially and become
comparable to other relevant scattering times over parts of the
spectrum. The increasing importance of this higher-order anharmonic
channel at elevated temperature is consistent with the stronger
temperature dependence of four-phonon scattering rates
\cite{feng_four_2017}. The lifetime spectra thus provide microscopic
support for the experimentally inferred anharmonic limitation in the
higher-temperature regime, while showing that four-phonon processes
make a non-negligible contribution in addition to three-phonon
scattering.

In contrast, the boundary-related phonon lifetimes exhibit negligible
temperature dependence over the considered temperature range. Their
relative importance nevertheless increases upon cooling as the
three-phonon and four-phonon lifetimes become longer. Boundary
scattering can therefore limit phonons that would otherwise retain long
intrinsic lifetimes and mean free paths, providing a microscopic basis
for the boundary-limited suppression observed experimentally. In all three cases, the effective boundary term of Eq.~\eqref{eq:boundary_rate} acts mainly on long-mean-free-path, low-frequency acoustic phonons regardless of their propagation direction, removing 81--82\,\% (150\,K) and 65\,\% (300\,K) of the cross-plane heat carried below 2\,THz in both films. The thickness suppression of Eq.~\eqref{eq:suppression}, in contrast, mainly removes acoustic phonons traveling close to the film normal and is the only term that differs between the films, removing in the presence of the boundary term 9--10\,\% of the bulk value at 200\,nm but only 4--5\,\% at 500\,nm.

The influence of O-on-N substitutional disorder is clearly resolved
by comparing Case~2 (Figures~\ref{fig:ScN_phonon_lifetime}a and~\ref{fig:ScN_phonon_lifetime}b) with Case~3 (Figures~\ref{fig:ScN_phonon_lifetime}c and~\ref{fig:ScN_phonon_lifetime}d). At the lower substitution level in
Case~2, the corresponding phonon lifetimes remain comparatively long
across most of the low- and intermediate-frequency spectrum and decrease
primarily toward higher frequencies. Increasing the substitution
concentration in Case~3 produces a pronounced reduction in these
lifetimes, with the strongest effect occurring in the higher-frequency
part of the spectrum. This trend is qualitatively consistent with the frequency-selective
nature of substitutional point-defect mass-disorder scattering. In the
long-wavelength limit, such scattering is commonly described by an
approximately \(\omega^4\) dependence, whereas deviations are expected
at higher frequencies owing to lattice dispersion and the
mode-dependent phonon density of states
\cite{Klemens1955, Abeles1963, Garg2011Disorder}. The calculated spectra therefore
indicate that O-on-N substitution does not affect all phonon modes
uniformly, but preferentially reduces the lifetimes of higher-frequency
modes as the substitutional atom concentration is increased.

The cumulative-conductivity spectra in Figure~\ref{fig:ScN_cumulative} show the macroscopic consequence of this
mode-selective scattering. For both film thicknesses and temperatures,
\(\kappa\) accumulates most strongly over the broad
intermediate-frequency range and approaches saturation at the upper end
of the phonon spectrum. The Case~1 and Case~2 curves remain close over
almost the complete frequency range, demonstrating that the lower
substitution level provides only a small additional resistance beyond
three-phonon, four-phonon, phonon--electron, and boundary scattering. A
clear separation appears only for Case~3, primarily in the
intermediate- to high-frequency range where the substitutional lifetimes
are strongly reduced. The resulting decrease in the final cumulative
conductivity confirms that only sufficiently strong substitutional
disorder produces a pronounced additional suppression of thermal
transport.

At both thicknesses, the final calculated conductivity is higher at
150~K than at 300~K. This is consistent with the experimental increase
in \(\kappa\) upon cooling from the high-temperature regime toward the
broad maximum or plateau. Although the thermal population decreases
upon cooling, the concurrent weakening of three-phonon and four-phonon
scattering produces longer phonon lifetimes, and this effect dominates
between 300 and 150~K. The cumulative conductivity is also consistently
higher for the 500~nm film than for the 200~nm film, reproducing the
experimentally observed direction of the thickness dependence. The
calculated separation between the two thicknesses, which originates solely from Eq.~\eqref{eq:suppression}, nevertheless remains
much smaller than in the measurements, confirming that finite-size suppression at the film surfaces accounts for only a minor part of the experimental thickness dependence (Section~2.1).

The comparison indicates that, in addition to intrinsic anharmonic
scattering, boundary limitation produces a clear further suppression of
\(\kappa\) in ScN, but does not fully account for the measured
values. The remaining deviation between experiment and calculation may
be explained by scattering not represented explicitly in the model,
such as vacancies, defect complexes, and residual structural disorder, and by a microstructural length that differs between the films. 

\subsection{Growth-Temperature-Dependent Thermal Transport}

The literature comparison in Table~S1 already
suggests that film thickness alone cannot account for thermal transport
in ScN. In the nominally comparable 400--520~nm thickness range,
reported room-temperature values vary from approximately
\(12.5\) to \(20.7~\mathrm{W\,m^{-1}\,K^{-1}}\), whereas the 500~nm
film investigated here reaches
\(24.6~\mathrm{W\,m^{-1}\,K^{-1}}\). Notably, despite differences in
substrate and deposition method, the higher thermal-conductivity values
in this thickness range are associated with higher growth temperatures,
pointing to a processing-dependent contribution to phonon transport. The same trend holds at a thickness of about 200~nm: sputtered films grown at 800\,$^\circ$C on Al$_2$O$_3$(0001) reach 12.5--13~W\,m$^{-1}$\,K$^{-1}$ \cite{burcea_influence_2022, Bouteiller2025}, comparable to the 13.8~W\,m$^{-1}$\,K$^{-1}$ of our 200~nm film, whereas films grown at 400--700\,$^\circ$C exhibit phonon conductivities of only 5.4--10.5~W\,m$^{-1}$\,K$^{-1}$ \cite{Kerdsongpanya2017}.
While this comparison alone cannot separate the effects of substrate,
deposition route, stoichiometry, impurity content, and microstructure,
it suggests that growth-controlled structural quality is an important
extrinsic factor. To investigate this contribution within a single
growth platform, a dedicated growth-temperature series was examined in
which \(T_\mathrm{G}\) was varied while the remaining PAMBE conditions
were kept nominally constant.

\begin{figure*}[!t]
    \centering
    \includegraphics[width= 0.70\textwidth]{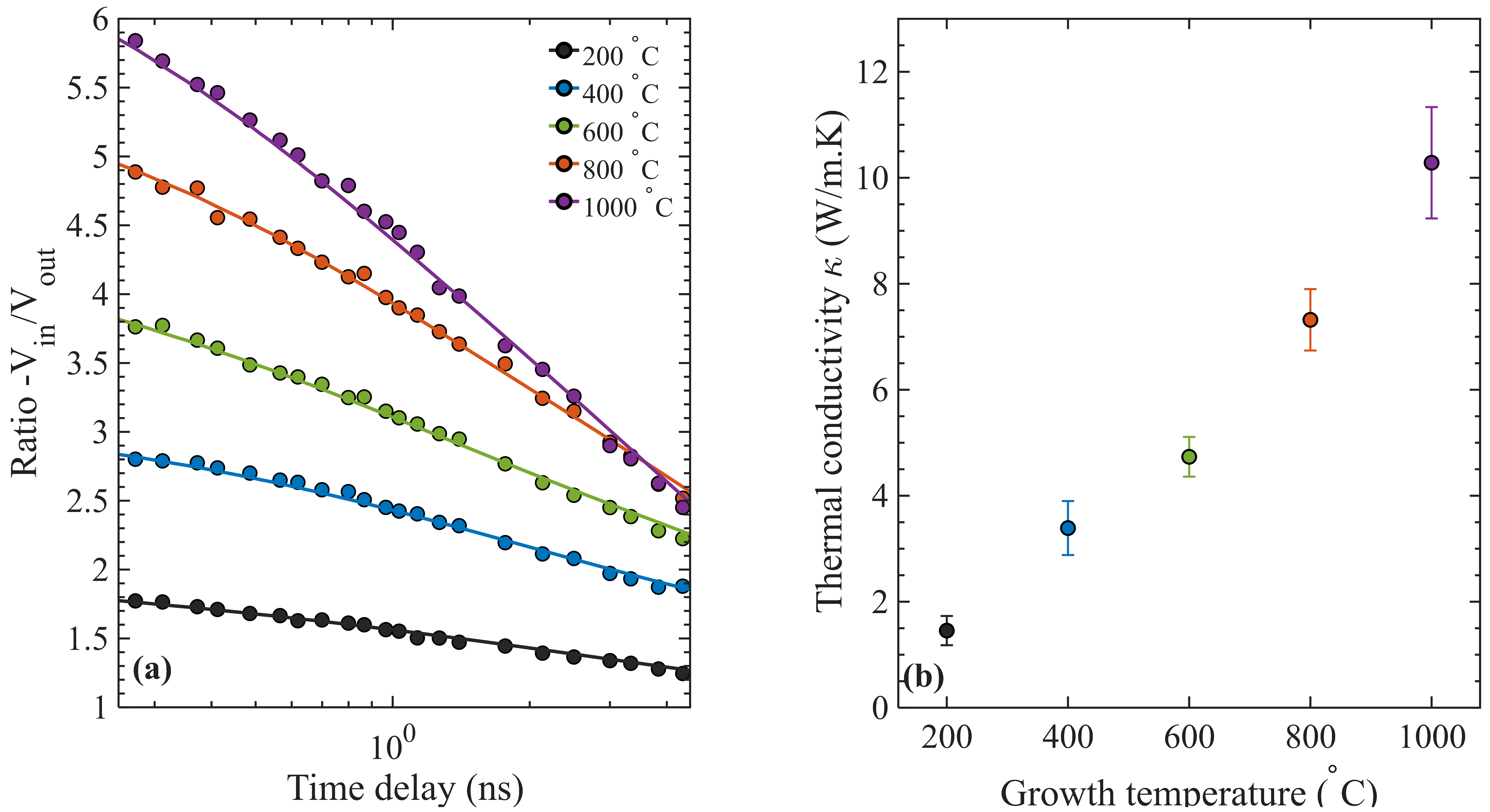}
    \caption{Room-temperature TDTR response and extracted cross-plane
    thermal conductivity of the ScN growth-temperature series.
    \textbf{(a)} Measured
    \(-V_\mathrm{in}/V_\mathrm{out}\) ratios (symbols) and
    corresponding best-fit curves obtained using the multilayer
    heat-diffusion model (solid lines) for films grown at temperatures between 200 and
    \(1000\,^{\circ}\mathrm{C}\).
    \textbf{(b)} Extracted room-temperature cross-plane thermal
    conductivity as a function of growth temperature. The displayed
    bounds represent the values obtained by repeating the TDTR analysis
    using the film thicknesses determined independently by
    cross-sectional SEM and ellipsometry.}
    \label{fig:ScN_growth_temperature}
\end{figure*}

\begin{figure*}[!t]
    \centering
    \includegraphics[width=0.7\textwidth]{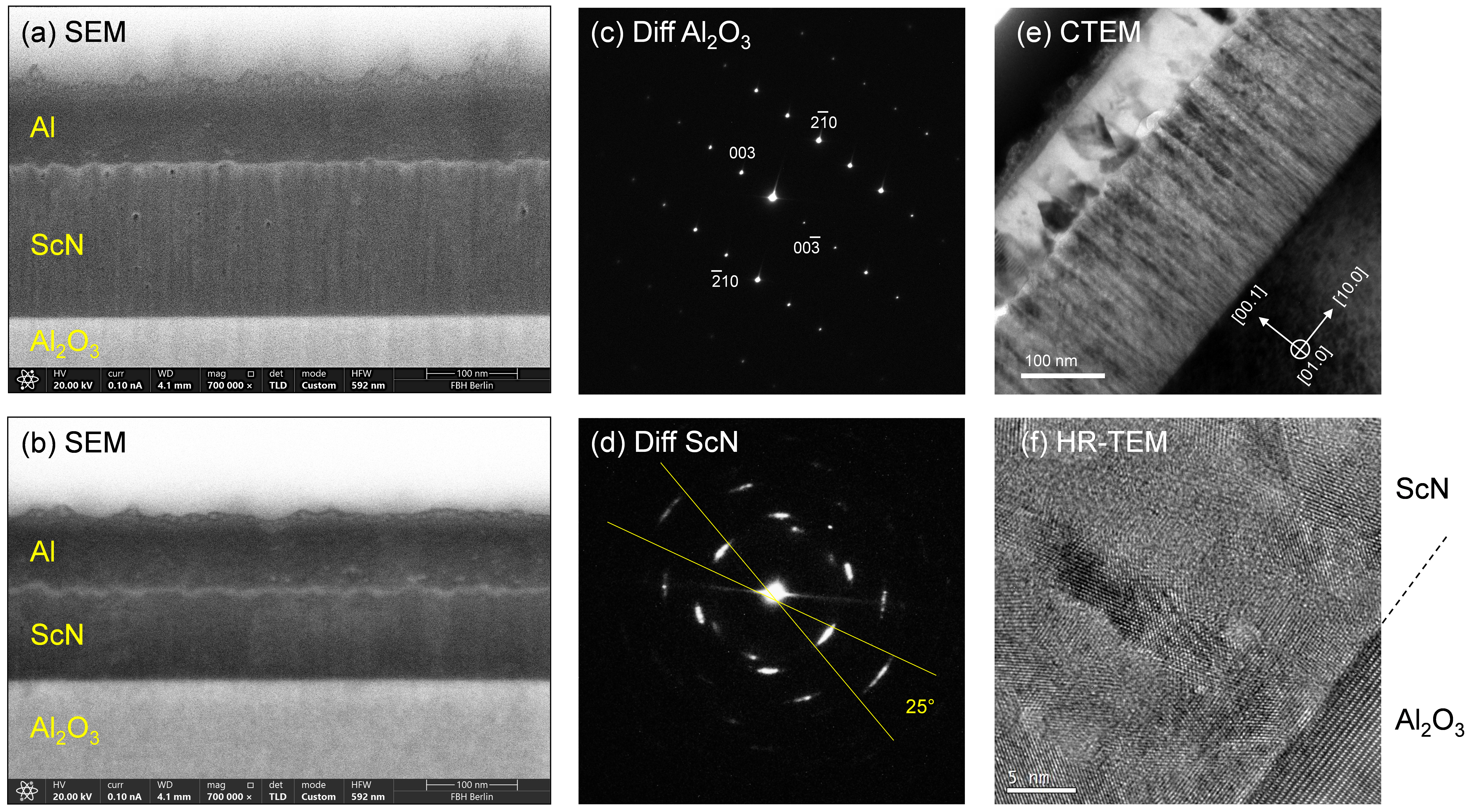}
   
\caption{Growth-temperature-dependent microstructure and crystallographic characterization of ScN thin films. (a,b) Cross-sectional SEM images of ScN films grown at 200~$^\circ$C and 1000~$^\circ$C, respectively, revealing pronounced vertical contrast features in the low-temperature-grown film that are substantially less evident at higher growth temperature. (c,d) Electron diffraction patterns acquired from the Al$_2$O$_3$ substrate and ScN layer of the film grown at 200~$^\circ$C, respectively. While the substrate exhibits well-defined diffraction spots, the ScN layer shows arc-like reflections with an angular spread of approximately 25$^\circ$, indicating substantial crystallographic orientation variations between neighboring crystallites. (e) Conventional TEM image of the 200~$^\circ$C film revealing a continuous ScN layer with pronounced columnar diffraction contrast. The contrast variations are attributed to differently oriented crystalline columns rather than porosity. (f) High-resolution TEM image of the Al$_2$O$_3$/ScN interface resolving individual crystalline domains within the ScN layer, with local lateral dimensions of approximately 4--6~nm.}

    \label{fig:ScN_growth_SEM}
\end{figure*}

Figure~\ref{fig:ScN_growth_temperature}(a) shows the measured room-temperature TDTR ratios and the corresponding best-fit curves for the ScN films grown between 200 and \(1000\,^{\circ}\mathrm{C}\). The TDTR ratio exhibits a systematic increase with increasing growth temperature. Under the one-dimensional heat-flow conditions, the TDTR response is sensitive to the cross-plane thermal transport properties of the multilayer structure\cite{cahill_analysis_2004, Emtenani2026}. As all measurements were performed at the same temperature using the same substrate material, transducer material, nominal transducer thickness, and experimental conditions, the systematic evolution of the TDTR traces reflects a pronounced growth-temperature dependence of the thermal response, consistent with the increase in thermal conductivity extracted from the multilayer fits.

The ScN thicknesses were determined independently by cross-sectional
SEM and ellipsometry, and the TDTR analysis was repeated using both
values to establish the corresponding bounds of the extracted thermal
conductivity. As shown in
Figure~\ref{fig:ScN_growth_temperature}(b), the room-temperature
cross-plane thermal conductivity increases systematically with growth
temperature, from 1.5~W\,m$^{-1}$\,K$^{-1}$ (bounds 1.2--1.7~W\,m$^{-1}$\,K$^{-1}$) for the film grown at
\(200\,^{\circ}\mathrm{C}\) to 10.3~W\,m$^{-1}$\,K$^{-1}$ (9.2--11.4~W\,m$^{-1}$\,K$^{-1}$) at
\(1000\,^{\circ}\mathrm{C}\), i.e., by a factor of about 7. The increase in \(\kappa\) with
\(T_\mathrm{G}\) persists across the complete thickness-dependent
bounds, demonstrating that the observed trend cannot be attributed to
thickness uncertainty alone. This increase occurs even though the apparent film thickness decreases substantially across
the same growth-temperature range. The trend is therefore opposite to that
expected from thickness-dependent boundary scattering alone and
demonstrates that growth-induced microstructure controls the thermal
response of this series.

The cross-sectional SEM images in Figure~\ref{fig:ScN_growth_SEM}(a,b) show a clear evolution of the ScN microstructure with growth temperature. At \(200\,^\circ\mathrm{C}\), pronounced vertical contrast features are observed within the ScN layer, whereas these features are much less evident at \(1000\,^\circ\mathrm{C}\). To clarify the origin of these contrast features, the
film grown at $200\,^{\circ}\mathrm{C}$ was further
investigated by transmission electron microscopy (TEM). Bright-field (BF) and dark-field (DF) scanning transmission electron microscopy
(BF-/DF-STEM, Figure~S2) shows a continuous ScN layer
with individual columns exhibiting pronounced
diffraction contrast, while conventional electron
diffraction (Figure~\ref{fig:ScN_growth_SEM}(c,d)) and scanning nanobeam diffraction (SNBD, Figure~S3) confirm substantial
variations in crystallographic orientation between the columns. The SNBD orientation maps (Figure~S3) directly resolve these local orientation variations, and conventional TEM and HRTEM (Figure~\ref{fig:ScN_growth_SEM}(e,f) and Figure~S4) reveal a characteristic lateral column width of approximately 4--6~nm. The film grown at low temperature can therefore be described as a nanoscale columnar crystalline structure with substantial orientational variation between neighboring columns.

This microstructural evolution is consistent with the reduced adatom mobility expected at low growth temperatures \cite{Petrov2003, Rao2020ESB}. Limited surface diffusion and the Ehrlich--Schwoebel step-edge barrier hinder lateral coalescence and grain-boundary migration, promoting the formation of smaller and differently oriented crystalline regions \cite{Ehrlich1966,Schwoebel1966,Rao2020ESB}. The resulting increase in internal boundaries enhances phonon scattering and limits the phonon mean free path, thereby suppressing the thermal conductivity \cite{Wang2011}. For ScN sputtered on MgO(001), Rao \textit{et al.} showed that films grown at 600\,$^\circ$C exhibit pyramidal growth regions with multiple in-plane orientations and loss of epitaxy after 80--100~nm, whereas growth at 800\,$^\circ$C yields nominally single-crystalline films, and that the rocking-curve width decreases from 1.26$^\circ$ to 0.50$^\circ$ over this range \cite{Rao2020ESB}. In contrast to those films, the TEM data of our 200\,$^\circ$C film show no voids between the columns. For sputtered ScN on Al$_2$O$_3$(0001), lower growth temperatures were likewise associated with smaller coherent-domain sizes and lower phonon thermal conductivity \cite{Kerdsongpanya2017}. The strong increase in $\kappa$ with $T_\mathrm{G}$ observed here can therefore be attributed to the growth-induced evolution toward larger and more uniformly oriented crystalline regions, which reduces internal phonon boundary scattering. 

\section{Conclusion}

In this work, we investigated the interplay between
finite-size effects and microstructural disorder in the
thermal conductivity of PAMBE-grown ScN thin films by
combining TDTR measurements, first-principles
Boltzmann transport calculations, and electron microscopy.
At room temperature, the cross-plane thermal conductivity
increases from $13.8~\mathrm{W\,m^{-1}\,K^{-1}}$ for the
200~nm film to $24.6~\mathrm{W\,m^{-1}\,K^{-1}}$ for the
500~nm film, demonstrating a pronounced thickness
dependence. Temperature-dependent measurements of the
200 and 500~nm films, together with first-principles
calculations, show that boundary scattering at the film surfaces accounts for less than one third of this increase, which is instead dominated by a thickness-dependent microstructural length, and provide microscopic insight into the
contributions of intrinsic anharmonicity,
phonon--electron interactions, boundary scattering,
and substitutional disorder to thermal conductivity; substitutional oxygen at realistic concentrations has a negligible effect.

In contrast, the growth-temperature series reveals a
pronounced influence of growth-controlled microstructure
on thermal transport. The room-temperature cross-plane
thermal conductivity increases by a factor of about 7, from 1.5 to 10.3~W\,m$^{-1}$\,K$^{-1}$, as the
growth temperature rises from 200 to 1000~$^\circ$C, although the film thickness decreases, demonstrating that
finite-size effects alone cannot explain the observed
trend. Electron microscopy reveals nanoscale crystalline
columns with substantial crystallographic-orientation
variations in the low-temperature-grown ScN film,
consistent with enhanced phonon scattering at internal
crystalline boundaries.
Together with the comparison of previously reported ScN thermal conductivities, these findings identify growth-temperature-dependent crystalline microstructure as an important factor contributing to the variation in reported values and highlight the importance of considering both film dimensions and growth temperature when engineering thermal transport in ScN thin films.

\section{Methods}

\subsection{Thin-film growth and sample sets}

ScN thin films were grown directly on Al$_2$O$_3$(0001) substrates under N-rich conditions using plasma-assisted molecular beam epitaxy (PAMBE). Detailed growth conditions have been reported elsewhere~\cite{Dinh2023,dinh_pra_2024,duc_acs_aem_2025}. Two sets of ScN samples were prepared to decouple finite‑size effects from growth‑condition effects while keeping the Sc and N fluxes constant in both series. (i) A thickness series was grown at a fixed substrate temperature of $T_\mathrm{G}=1000\,^\circ$C with nominal thicknesses of 85~nm, 200~nm, and 500~nm, obtained by varying the growth time; the 85~nm film was measured at room temperature only. (ii) A growth-temperature series of nominally 120--190~nm ScN films was grown using the same growth time, with $T_\mathrm{G}$ set to discrete values between 1000~$^\circ$C and 200~$^\circ$C ($\Delta T = 200$~°C). 

\subsection{Structural characterization}
    
All ScN films exhibit (111) surface orientation with twinned domains, as confirmed by X‑ray diffractometry~\cite{Dinh2023,dinh_pra_2024,duc_acs_aem_2025}.
For the thickness series, the full width at half maximum (FWHM) of the ScN~111 X‑ray rocking curve (XRC) slightly decreases from 0.73° to 0.69° as the film thickness is increased from 200 to 500~nm. This trend suggests that, under N‑rich growth conditions, the lateral growth rate is insufficient to fully coalesce and reduce structural defects. As a result, the films develop a columnar microstructure with small in‑plane grain sizes, misorientation between twinned domains, and occasional secondary domain orientations, i.e., ScN(001) inclusions~\cite{Dinh2023,duc_acs_aem_2025}. These features limit the extent of crystallinity improvement with increasing thickness and therefore lead only to a small narrowing of the XRC FWHM.

For the growth-temperature series, the XRC FWHM increases
strongly from 0.75° to 10° with decreasing growth
temperature, even though the apparent film
thickness increases. This pronounced broadening indicates
a substantial increase in crystallographic orientation
spread at lower growth temperatures, consistent with
reduced adatom mobility and limited lateral coalescence.
The SEM and TEM observations further support this
interpretation, revealing pronounced columnar contrast
and substantial crystallographic misorientation between
nanoscale crystalline columns in the film grown at
200\,°C.

\subsection{Scanning electron microscopy}

Cross-sectional scanning electron microscopy (SEM) was
used to characterize the morphology and determine the
film thicknesses of the ScN growth-temperature series.
The images were further used to examine the
growth-temperature-dependent evolution of the film
microstructure, as presented in Figure~6(a,b).

\subsection{Ellipsometry}

The film thicknesses of the ScN growth-temperature series were determined by phase-modulated ellipsometry at the Leibniz-Institut f\"ur Kristallzüchtung (IKZ) using a UVISEL Plus ellipsometer from Horiba. Measurements were carried out in the 1.35 to 6.5~eV spectral range at an angle of incidence of 70.2° and an analyzer position of 45°. The data were analyzed using the Woollam WVASE software employing a model similar to that described in Ref.\ \cite{Gruembel2026}.

\subsection{Experimental techniques}

\subsubsection{Time-domain thermoreflectance}
The cross-plane thermal conductivity of the ScN thin films was measured using a two-color time-domain thermoreflectance (TDTR) setup. Prior to the measurements, all samples were coated with an approximately 100~nm thick Al layer, which served as an optical transducer. The setup is based on a picosecond pulsed laser with a pulse duration of approximately 5.5~ps and a repetition rate of 76~MHz, using a 516~nm pump beam and a 1032~nm probe beam. The pump beam was intensity-modulated by an electro-optic modulator at 10~MHz, and the thermoreflectance response was detected using a lock-in amplifier. The pump and probe beam sizes were determined directly on the sample surface using the back-reflection knife-edge method. The measured TDTR ratio signal was analyzed using a multilayer heat-diffusion model\cite{cahill_analysis_2004} to extract the total thermal conductivity of the ScN layer. Further details are given in Ref.~\cite{Emtenani2026, Emtenani2026Thesis}.  
The temperature-dependent thermal boundary conductance at the Al/ScN interface for the 200 and 500\,nm ScN films is presented in Figure~S5 of the Supplementary Information.

Temperature-dependent TDTR measurements were performed from $T=$60~K to 400~K using a cryostat (Janis ST-500), to determine $\kappa(T)$ of the 200 and 500~nm films; the growth-temperature series was measured at room temperature.

\subsubsection{Frequency-domain photoreflectance}

Complementary measurements on the 200~nm ScN film were
performed using frequency-domain photoreflectance (FDPR). In contrast to TDTR, the FDPR measurements were performed directly on the bare ScN surface without depositing a metal transducer layer, providing an independent validation of the thermal conductivity obtained from TDTR. In this
transducer-free approach, an intensity-modulated pump beam periodically
perturbed the sample, while a continuous-wave probe beam monitored the resulting change in reflectance. The detected photoreflectance signal
contains contributions from both heat diffusion and photoexcited carrier ambipolar diffusion, and was analyzed as a function of modulation frequency using a 
carrier--temperature model that accounts for thin-film-on-substrate geometry\cite{Nathwani2026}. A pump wavelength of 458~nm and a probe wavelength of 532~nm were used. The thin-film thermal conductivity and the ratio of the carrier-induced-reflectance coefficient to the thermoreflectance coefficient were the two fitting parameters. These parameters were extracted by least-squares minimization of the difference between the calculated and measured phase.

\subsubsection{Electron Microscopy}
Focused Ion Beam (FIB) preparation and Transmission Electron Microscopy (TEM): Cross-sectional TEM lamellae were prepared using a Thermo Fisher Scientific Helios 5 UX focused ion beam/scanning electron microscope (FIB/SEM). Prior to milling, a protective  tungsten (W) layer was deposited on top of the Al layer. The lamellae were progressively thinned, starting at 30 kV and 0.75 nA with a $2^\circ$ pre-tilt, followed by low-energy cleaning and final thinning at 5 kV and 63 pA with a $4.5^\circ$ pre-tilt. The final specimen thickness in the investigated regions was below 30 nm. TEM was performed using a JEOL JEM-2200FS operated at 200 kV. Conventional TEM (CTEM) and high-resolution TEM (HRTEM) images were recorded using a 1k$\times$1k MultiScan CCD camera. Electron diﬀraction patterns were acquired in energy-filtered mode using a 2 eV energy-selecting slit. Bright-field and dark-field STEM images were acquired using a nominal probe size of approximately 0.7 nm. Scanning nanobeam diﬀraction (SNBD/4D-STEM) datasets were recorded with a nominal probe size of approximately 1 nm using the NanoMEGAS ASTAR system without beam precession. At each scan position, the recorded diﬀraction pattern was compared with simulated diﬀraction templates to determine the local crystalline phase and crystallographic orientation.

\subsection{First-principles calculations and BTE modeling}

Theoretically, the cross-plane thermal conductivity of ScN can be obtained through a three-stage first-principles-to-thermal-transport workflow. In the first stage, density-functional and lattice-dynamical calculations were performed to obtain the harmonic, anharmonic, and electron--phonon quantities required for thermal transport calculations. In the second stage, these quantities were supplied to \texttt{elphbolt}, which solves the decoupled and coupled electron and phonon Boltzmann transport equations (BTEs) from first principles \cite{Protik2022}. In the third stage, the bulk \texttt{elphbolt} outputs were post-processed with a dedicated cross-plane routine based on a generalized Vermeersch suppression model to obtain the thickness-dependent thermal conductivity along a chosen film normal \cite{Vermeersch2016}.

\subsubsection{First-principles inputs}

The calculations were based on rocksalt ScN represented by its primitive two-atom unit cell. Self-consistent field calculations were performed using \textsc{Quantum ESPRESSO} \cite{Giannozzi2009} with a \(12\times12\times12\) Monkhorst--Pack \(k\)-point grid. The converged electronic ground state was then used as the basis for the lattice-dynamical calculations.

Second-order interatomic force constants were obtained from phonon calculations using a $6\times6\times6$ supercell. These harmonic force constants determine the phonon frequencies $\omega_{\mathbf{q}\nu}$, phonon energies $\varepsilon_{\mathbf{q}\nu}=\hbar\omega_{\mathbf{q}\nu}$, and phonon group velocities $\mathbf{v}_{\mathbf{q}\nu}$ required in the transport stage. Third-order interatomic force constants were generated using \texttt{thirdorder.py} in the \texttt{ShengBTE} workflow \cite{Li2014}, adopting a $5\times5\times5$ supercell with interactions considered up to the sixth-nearest neighbor. Fourth-order interatomic force constants were generated with
\texttt{Fourthorder.py} from the \textsc{FourPhonon}
package~\cite{han2022fourphonon}, adopting a $4\times4\times4$ supercell
with interactions considered up to the fourth-nearest neighbor. Electron--phonon coupling quantities were obtained with the EPW package \cite{Noffsinger2010,Ponce2016}, using the same structural framework as in the \textsc{Quantum ESPRESSO} calculations so that the harmonic, anharmonic, and electron--phonon stages remained mutually consistent. The role of the EPW/Wannier stage was to construct the real-space and Wigner--Seitz representations needed by \texttt{elphbolt} to reconstruct the electronic Hamiltonian, dynamical matrices, and electron--phonon matrix elements on dense transport meshes. In practice, this stage provides the interpolated quantities required to evaluate phonon--electron scattering and, when needed, to solve the coupled electron--phonon transport problem.

\subsubsection{Thermal transport calculations}

Thermal transport calculations were carried out with \texttt{elphbolt}, an \textit{ab initio} solver for the coupled electron--phonon BTEs \cite{Protik2022}. The electron and phonon transport equations were solved iteratively. The ScN primitive cell was defined with two chemical species and two basis atoms. The phonon Brillouin zone was sampled on a \(25 \times 25 \times 25\) \(q\)-mesh, while the electronic mesh was refined relative to the phonon mesh using a mesh refinement factor of 4. The coarse Wannier interpolation grid was set to \(6 \times 6 \times 6\). A Fermi-window thickness of \(0.4\ \mathrm{eV}\) was used to restrict the transport-active electronic states around the Fermi level.

For the phonon channel, the bulk thermal conductivity tensor can be written in terms of the branch-resolved response function $\mathbf{F}_{\mathbf{q}\nu}$ as
\begin{equation}
\kappa^{\mathrm{ph}}_{\alpha\beta}
=
\frac{1}{N_q \Omega k_{\mathrm{B}} T}
\sum_{\mathbf{q}\nu}
\varepsilon_{\mathbf{q}\nu}\,
n^{0}_{\mathbf{q}\nu}\!\left(n^{0}_{\mathbf{q}\nu}+1\right)
v_{\mathbf{q}\nu,\alpha}\,
F_{\mathbf{q}\nu,\beta},
\label{eq:kappa_bulk_tensor}
\end{equation}
where $N_q$ is the number of sampled phonon wave vectors, $\Omega$ is the
primitive-cell volume, $\varepsilon_{\mathbf{q}\nu}$ is the phonon energy,
$n^{0}_{\mathbf{q}\nu}$ is the equilibrium Bose--Einstein occupation,
$v_{\mathbf{q}\nu,\alpha}$ is the phonon group-velocity component along
Cartesian direction $\alpha$, and $F_{\mathbf{q}\nu,\beta}$ is the
corresponding component of the nonequilibrium phonon response function.
In the decoupled phonon calculation, $\mathbf{F}_{\mathbf{q}\nu}$ reflects
the action of phonon--phonon and phonon--electron scattering. In the
coupled solution, the same quantity also contains the effect of
electron--phonon drag through the self-consistent solution of the electron
and phonon BTEs.

\subsubsection{Scattering channels and case definitions}

Five scattering channels were considered in this work: intrinsic three- and four-phonon scattering, phonon--electron scattering, scalar boundary scattering, and substitution-induced mass-disorder scattering. The intrinsic anharmonic phonon scattering is represented by \(W_{3\mathrm{ph}}\) and \(W_{4\mathrm{ph}}\), which originate from the third and fourth-order interatomic force constants, respectively. Phonon--electron scattering is represented by \(W_{\mathrm{ph\text{-}e}}\), which is evaluated from the EPW/Wannier electron--phonon quantities supplied to \texttt{elphbolt}.

The calculations were organized into three main cases. In Case 1, intrinsic anharmonic phonon--phonon scattering, phonon--electron scattering, and an additional scalar boundary-scattering term were included, so that the total phonon scattering rate was written as
\begin{equation}
W^{(1)} = W_{4\mathrm{ph}} + W_{3\mathrm{ph}} + W_{\mathrm{ph-e}} + W_{\mathrm{bound}}.
\label{eq:case1}
\end{equation}
The boundary term was treated through a characteristic length $L = \SI{100}{nm}$; in scalar form, its rate may be written as
\begin{equation}
W_{\mathrm{bound},\mathbf{q}\nu} = \frac{\lVert \mathbf{v}_{\mathbf{q}\nu} \rVert}{L}.
\label{eq:boundary_rate}
\end{equation}
This term describes phonon scattering at grain boundaries: a phonon with group velocity $\mathbf{v}_{q\nu}$ crosses a grain of size $L$, so every mean free path is limited to $L$, independently of frequency, direction and temperature. We use $L=100$\,nm as a reference value, comparable to the average surface grain size of about 100--120\,nm obtained from AFM, and vary $L$ between 20 and 160\,nm to obtain the band shown in Figure~\ref{fig:ScN_case2_3ph_4ph}. Replacing the isotropic grain term and the thickness correction by the columnar-grain model of Sood \textit{et al.} \cite{sood2016anisotropic} increases the calculated cross-plane conductivity by only 2--12\,\% between 50 and 500\,K (2--7\,\% between 100 and 300\,K).

In Case 2, substitution scattering due to O atoms replacing N atoms was added on top of Case 1:
\begin{equation}
W^{(2)} = W_{4\mathrm{ph}} + W_{3\mathrm{ph}} + W_{\mathrm{ph-e}} + W_{\mathrm{bound}} + W_{\mathrm{subs}}.
\label{eq:case2}
\end{equation}
The substitution concentration was
\begin{equation}
c_{\mathrm{sub}}^{(2)} = 1 \times 10^{20}~\si{cm^{-3}}.
\label{eq:case2_conc}
\end{equation}

In Case 3, substitution scattering due to O atoms replacing N atoms was added on top of Case 1:
\begin{equation}
W^{(3)} = W_{4\mathrm{ph}} + W_{3\mathrm{ph}} + W_{\mathrm{ph-e}} + W_{\mathrm{bound}} + W_{\mathrm{subs}}.
\label{eq:case3}
\end{equation}
The substitution concentration was
\begin{equation}
c_{\mathrm{sub}}^{(3)} = 1 \times 10^{22}~\si{cm^{-3}}.
\label{eq:case3_conc}
\end{equation}

The substitution scattering was treated as a Tamura-type mass-disorder contribution \cite{Tamura1983}, whose strength scales with the mass-variance parameter
\begin{equation}
\Gamma = \sum_i f_i \left(1 - \frac{M_i}{\overline{M}}\right)^2,
\label{eq:tamura_gamma}
\end{equation}
where $f_i$ is the fractional abundance of species $i$ on the substituted sublattice, $M_i$ is its atomic mass, and $\overline{M}$ is the average sublattice mass. Increasing the O-on-N substitution level therefore increases the mass variance and strengthens the disorder scattering channel. For the three-phonon-only reference value given in Figure~S1, the \(W_{4\mathrm{ph}}\) term is omitted.

\subsubsection{Cross-plane post-processing}

At present, the thickness-dependent cross-plane conductivity is not produced directly as a built-in \texttt{elphbolt} output in the workflow used here. Therefore, a separate post-processing routine was employed to convert the bulk phonon response into a directional thin-film cross-plane conductivity. This routine reads the \texttt{elphbolt} outputs containing the crystal temperature, primitive-cell volume, phonon energies, phonon group velocities, and the branch-resolved phonon response functions, and then projects transport onto a chosen unit normal vector $\hat{\mathbf{n}}$ corresponding to the film cross-plane direction.

Following the generalized Vermeersch model \cite{Vermeersch2016}, a generalized cross-plane mean free path was defined for each phonon mode as
\begin{equation}
\Lambda^{\mathrm{gen}}_{\perp,\mathbf{q}\nu}
=
\frac{T \, \mathbf{F}_{\mathbf{q}\nu}\cdot\hat{\mathbf{n}}}
{\varepsilon_{\mathbf{q}\nu}}.
\label{eq:gmfp}
\end{equation}
The corresponding mode Knudsen number for a film of thickness $t$ is then
\begin{equation}
\mathrm{Kn}_{\mathbf{q}\nu}(t)
=
\frac{\left| \Lambda^{\mathrm{gen}}_{\perp,\mathbf{q}\nu} \right|}{t}.
\label{eq:kn}
\end{equation}
The modal suppression factor is written as
\begin{equation}
S_{\mathbf{q}\nu}(t)
=
\frac{1}{1 + 2\,\mathrm{Kn}_{\mathbf{q}\nu}(t)}.
\label{eq:suppression}
\end{equation}

The Bose--Einstein occupation factor entering the post-processing stage is
\begin{equation}
n^0_{\mathbf{q}\nu}
=
\frac{1}{\exp\!\left( \varepsilon_{\mathbf{q}\nu}/k_B T \right)-1},
\label{eq:bose}
\end{equation}
with the acoustic $\Gamma$-point singularity handled numerically in the implementation. After projection onto the film normal,
\begin{align}
v_{\perp,\mathbf{q}\nu} &= \mathbf{v}_{\mathbf{q}\nu}\cdot\hat{\mathbf{n}}, \label{eq:vproj}\\
F_{\perp,\mathbf{q}\nu} &= \mathbf{F}_{\mathbf{q}\nu}\cdot\hat{\mathbf{n}}, \label{eq:Fproj}
\end{align}
the thickness-dependent cross-plane thermal conductivity is evaluated as
\begin{equation}
\begin{aligned}
\kappa_{\perp}(t)
&=
\frac{1}{N_q \Omega k_B T}
\sum_{\mathbf{q}\nu}
S_{\mathbf{q}\nu}(t)\,
\varepsilon_{\mathbf{q}\nu}
\\
&\quad \cdot
n^0_{\mathbf{q}\nu}\!
\left(n^0_{\mathbf{q}\nu}+1\right)\,
v_{\perp,\mathbf{q}\nu}\,
F_{\perp,\mathbf{q}\nu},
\end{aligned}
\label{eq:kappa_crossplane}
\end{equation}

Equation~\eqref{eq:kappa_crossplane} makes it clear that the final $\kappa_{\perp}(t)$ inherits the full first-principles scattering physics encoded in the \texttt{elphbolt} response functions while also introducing finite-thickness suppression through the modal factor in Equation~\eqref{eq:suppression}. 

To model thin-film thermal transport, grain-boundary and O-on-N mass-disorder scattering were added to the intrinsic scattering rates through Matthiessen's rule, using the grain-boundary term of Equation~\eqref{eq:boundary_rate} and the mass-disorder term of Equation~\eqref{eq:tamura_gamma}, while the finite film thickness entered through the suppression factor of Equation~\eqref{eq:suppression}. The combined model enables a direct comparison between the intrinsic bulk-like $\kappa(T)$ predicted by DFT--BTE and the experimentally observed suppression and peak-shift behavior in thin films due to finite-size and microstructure-related scattering.

\subsubsection{Scope and limitations of the transport model}

The first-principles workflow describes a structurally perfect rocksalt ScN crystal, and the comparison with experiment must be read within that scope. Three classes of limitation apply.

First, the calculations do not explicitly account for twin or domain boundaries, crystallographic misorientation, dislocations, stacking faults, or other microstructural inhomogeneities. Electron microscopy of the film grown at 200\,$^\circ$C (Figure~\ref{fig:ScN_growth_SEM} and Figures~S2--S4) reveals nanoscale crystalline columns with substantial orientation variations, while providing no evidence that the pronounced dark SEM contrast originates from open porosity. Apart from the grain boundaries described by the effective boundary term of Eq.~\eqref{eq:boundary_rate}, these features are not included in the model, and their effect is expected to be strongest in the thinner and lower-$T_\mathrm{G}$ films.

Second, the treatment of the included extrinsic channels is effective rather than microscopic. Grain-boundary scattering is represented by a gray, isotropic rate [Eq.~\eqref{eq:boundary_rate}] and surface scattering by the modal suppression factor of Eq.~\eqref{eq:suppression}, rather than by a directional solution of the thin-film BTE with the measured surface roughness and specularity. 

Third, the measured and calculated quantities are not strictly identical. TDTR yields an effective cross-plane conductivity of the real film stack, including any residual influence of the transducer and film–substrate interfaces and of microstructural inhomogeneity, whereas the model yields the intrinsic conductivity of an idealized homogeneous layer. 

These limitations do not affect the qualitative conclusions (the hierarchy of scattering channels and the direction of the thickness and temperature trends),  but they set the expected accuracy of the absolute values and explain why the largest deviations occur near the conductivity maximum, where transport is most sensitive to extrinsic scattering (Section~2.1).

\section*{Data availability}

The data supporting the findings of this study are
available from the corresponding authors upon
reasonable request.

\section*{Code availability}

The codes used for the analysis and
thermal transport calculations are available
from the corresponding authors upon reasonable
request.

\section*{Acknowledgments}
The work was partially funded by the Deutsche Forschungsgemeinschaft (DFG, German Research Foundation) within the SPP 2477:  Nitrides4Future – Novel Materials and Device Concepts – project number 563156864.
We thank Dr. Nakib H. Protik and Dr. Marti Raya Moreno
for their constructive feedback and valuable assistance
with the implementation of the \texttt{elphbolt}
computational workflow for cross-plane thermal
conductivity calculations.

\section*{Declaration of AI use}

AI tools were used to assist with language refinement,
improve readability, support literature searches, and
provide occasional coding assistance. The authors
reviewed and verified all AI-assisted outputs and take
full responsibility for the scientific content, results,
and interpretations presented in the manuscript.

\section*{Author contributions}

P.E. and M.R.W. initiated and coordinated the study.
P.E. led and performed the temperature-dependent thermal
transport measurements and analysed the experimental data.
J.A.H. performed the first-principles calculations, developed
the theoretical transport model and analysed the computational
results. S.A.B. contributed to the experimental methodology,
thermal transport investigation and data analysis.
P.E., J.A.H. and S.A.B. jointly interpreted the experimental
and theoretical results, analysed the underlying microscopic
phonon-scattering mechanisms and prepared the manuscript.
M.M. and F.N. contributed to the experimental investigation,
data analysis and physical interpretation of the results.
D.V.D. grew the ScN thin films.
Q.S. performed and analysed the frequency-domain
photoreflectance measurements.
M.G.R., J.L. and J.R. contributed to the structural and
morphological characterisation.
T.W., I.H., H.\c{C}. and C.T.K. contributed to the electron
microscopy investigations and crystallographic analysis.
G.K. and C.T. contributed to the scientific discussion
and interpretation of the results.
S.H. supervised the theoretical investigation, and M.R.W.
supervised the experimental investigation and provided
overall scientific guidance.

\section*{Competing interests}

The authors declare no competing interests.

\bibliographystyle{unsrtnat}
\bibliography{myreference}

\clearpage
\onecolumn
\appendix
\setcounter{figure}{0}
\renewcommand{\thefigure}{S\arabic{figure}}
\renewcommand{\theHfigure}{S\arabic{figure}}
\setcounter{table}{0}
\renewcommand{\thetable}{S\arabic{table}}
\renewcommand{\theHtable}{S\arabic{table}}

\section*{Supplementary Information}

\section*{Bulk and thin-film thermal conductivity of ScN}

\begin{figure}[H]
  \centering
  \includegraphics[width=0.75\textwidth]{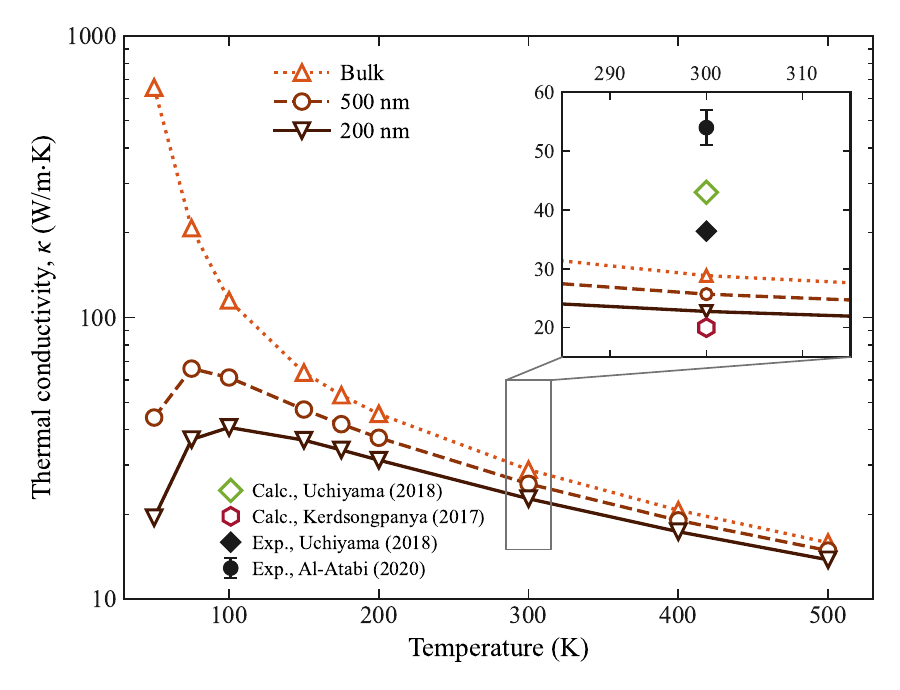}
  \caption{Calculated thermal conductivity of bulk ScN and of 500 nm and 200 nm ScN films as a function of temperature, including three- and four-phonon scattering; grain-boundary and mass-disorder scattering are not included. The inset magnifies the region around 300\,K and compares the calculations with previous first-principles predictions~\cite{Kerdsongpanya2017,uchiyama_phonon_2018} and with measurements on a 40\,$\mu$m thick film~\cite{uchiyama_phonon_2018} and on a bulk crystal~\cite{AlAtabi2020}.}
  \label{fig:bulk_kappa}
\end{figure}

Figure~\ref{fig:bulk_kappa} shows the calculated thermal conductivity of bulk ScN and the cross-plane thermal conductivity of 500 and 200\,nm ScN films, obtained from the full iterative solution of the phonon Boltzmann transport equation with three- and four-phonon scattering. Grain-boundary scattering and O-on-N substitutional mass-disorder scattering are not included, so the films differ from bulk only through the film thickness. At 300\,K, bulk ScN reaches 28.8\,W\,m$^{-1}$\,K$^{-1}$, compared with 33.8\,W\,m$^{-1}$\,K$^{-1}$ with three-phonon scattering only, and four-phonon scattering lowers the bulk value by 2.5, 15 and 24\,\% at 100, 300 and 500\,K. The film thickness alone lowers the 300\,K value by 11\,\% for the 500\,nm film (25.7\,W\,m$^{-1}$\,K$^{-1}$) and by 21\,\% for the 200\,nm film (22.8\,W\,m$^{-1}$\,K$^{-1}$). This reduction grows to 47 and 65\,\% at 100\,K, and the film values peak between 75 and 100\,K, whereas the bulk value keeps rising as the temperature falls. Both bulk values lie between previous first-principles predictions of 20~\cite{Kerdsongpanya2017} and 43\,W\,m$^{-1}$\,K$^{-1}$~\cite{uchiyama_phonon_2018}, and below the 36.4\,W\,m$^{-1}$\,K$^{-1}$ measured on a 40\,$\mu$m thick film~\cite{uchiyama_phonon_2018} and the $54\pm3$\,W\,m$^{-1}$\,K$^{-1}$ measured on a bulk crystal~\cite{AlAtabi2020}. The calculated ratio of the two film values, $25.7/22.8=1.13$, is much smaller than the measured ratio of 1.78 (main text, Section~2.1).

\section*{Structural Characterization}

\begin{figure}[H]
    \centering
    \includegraphics[width=\linewidth]{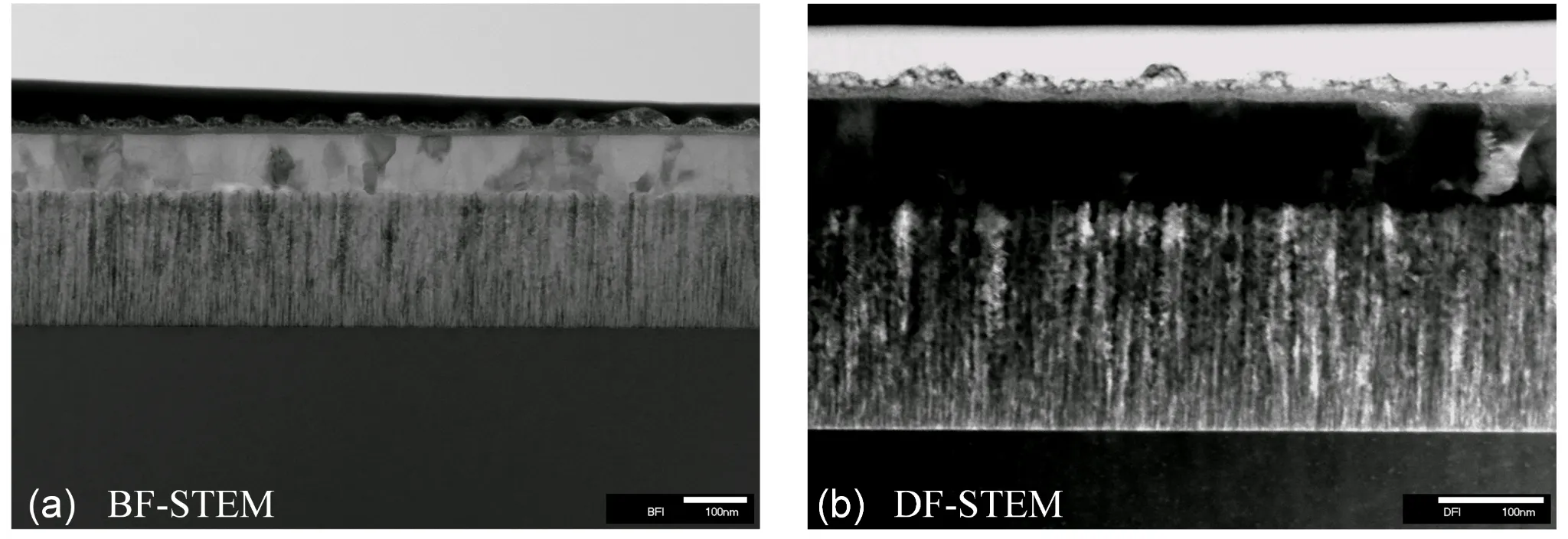}
    \caption{Bright-field and dark-field STEM imaging showing the individual layers are continuous across the investigated region. The contrast, particularly pronounced in the DF-STEM image, originates from individual crystallites/columns with different crystallographic orientations. The images show a pronounced columnar morphology without evidence of porosity. The dark uppermost layer corresponds to the W (tungsten) protective layer deposited during FIB preparation.}
    \label{fig:BF-STEM and DF-STEM}
\end{figure}

No voids are observed in the investigated region (Figure~\ref{fig:BF-STEM and DF-STEM}). Instead, the pronounced contrast variations, particularly evident in DF-STEM, originate from crystallites with different crystallographic orientations, indicating a continuous columnar microstructure rather than open porosity.

\begin{figure}[H]
    \centering
    \includegraphics[width=\linewidth]{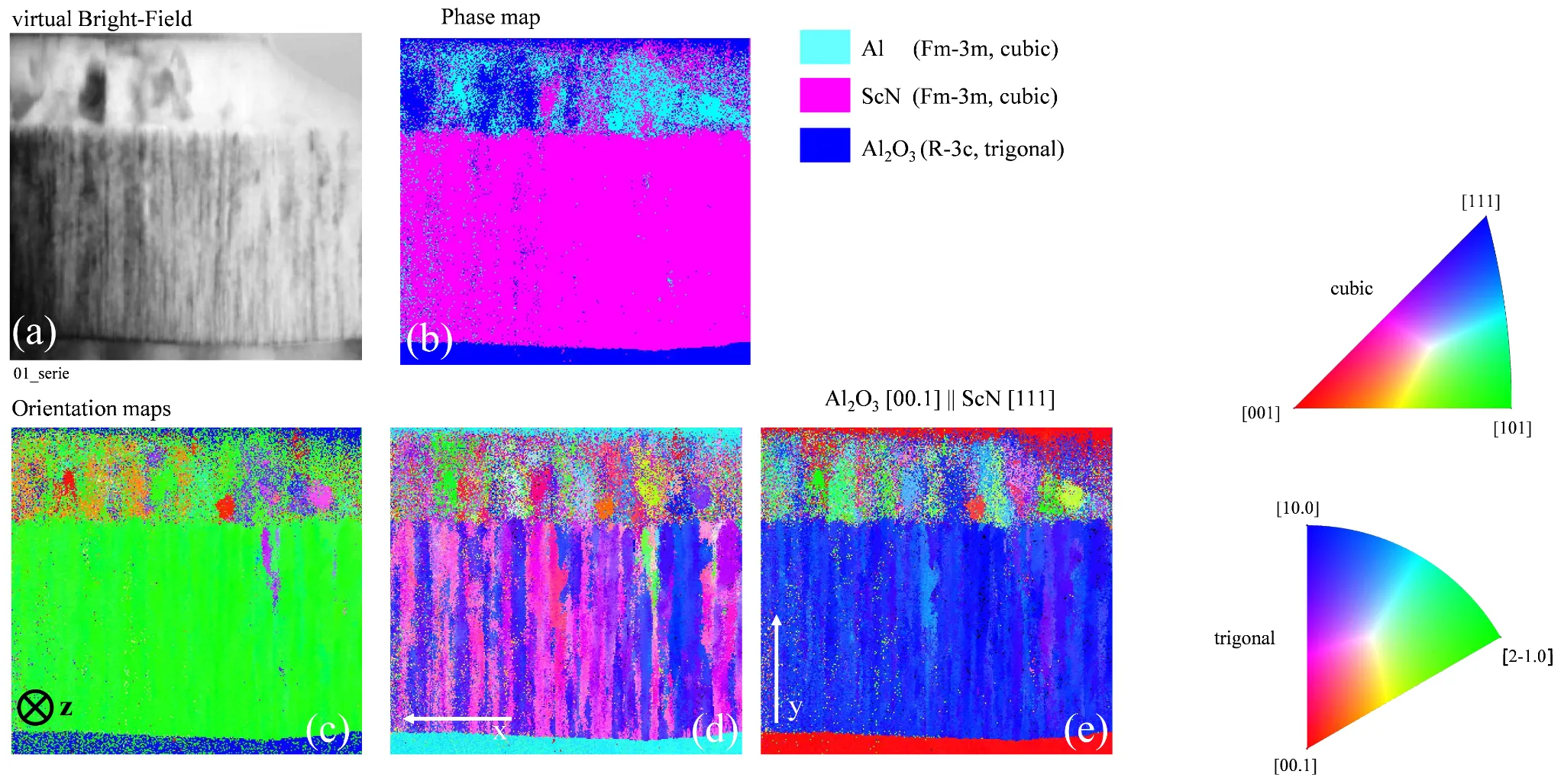}
    \caption{Crystallographic characterization of the ScN thin film grown at $200\,^{\circ}\mathrm{C}$. Electron diffraction patterns recorded at individual scan positions were compared with simulated diffraction templates to identify the crystalline phases and their orientations. The resulting phase map distinguishes the $\mathrm{Al_2O_3}$ substrate, rock-salt ScN, and Al layer. The orientation maps reveal lateral crystallographic orientation variations within the ScN layer, consistent with differently oriented neighboring columns. The out-of-plane orientation relationship is $\mathrm{Al_2O_3}\,[0001]\parallel\mathrm{ScN}\,[111]$.}
    \label{fig:SNBD}
\end{figure}

Figure~\ref{fig:SNBD} presents the crystallographic characterization of the ScN thin film grown at $200\,^{\circ}\mathrm{C}$. The electron diffraction patterns recorded at individual scan positions were compared with simulated diffraction templates to identify the constituent crystalline phases and their orientations. The resulting phase map identifies the trigonal $\mathrm{Al_2O_3}$ substrate, cubic rock-salt ScN (space group $Fm\bar{3}m$), and cubic Al (space group $Fm\bar{3}m$). The orientation relationship between the substrate and ScN is identified as $\mathrm{Al_2O_3}\,[0001]\parallel\mathrm{ScN}\,[111]$. The orientation maps reveal pronounced lateral crystallographic orientation variations within the ScN layer, indicating that neighboring columns exhibit different crystallographic orientations. These variations provide a crystallographic explanation for the contrast variations observed in the electron microscopy images.

\begin{figure}[H]
    \centering
    \includegraphics[width=\linewidth]{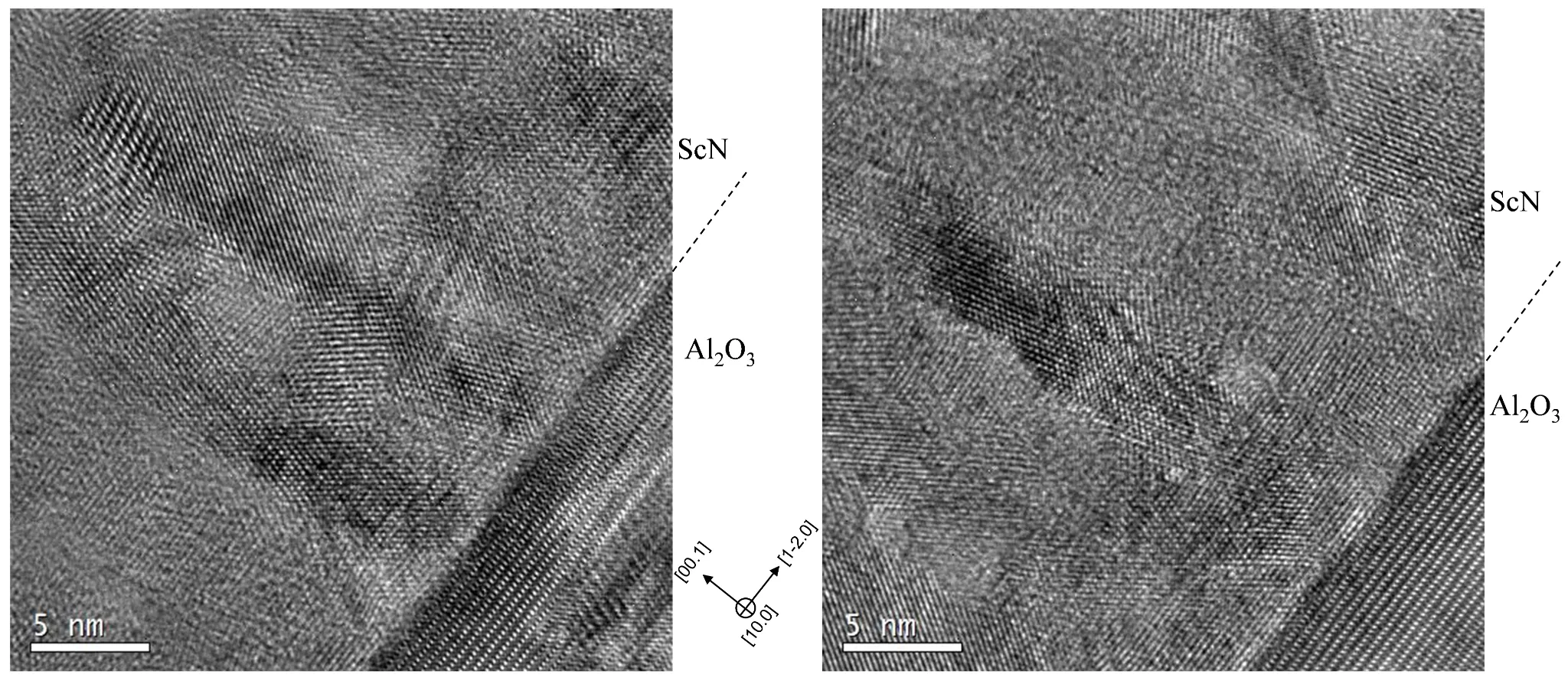}
    \caption{High-resolution TEM resolves the Al$_2$O$_3$/ScN interface and the internal crystalline structure of individual ScN columns. Individual columns can be followed crystallographically across the layer. Local lateral column widths of approximately 4--6 nm are observed in the investigated HRTEM region. The HRTEM image therefore provides direct real-space confirmation of the nanoscale columnar morphology inferred from STEM and SNBD.}
    \label{fig:HRTEM}
\end{figure}

\section*{TDTR thermal boundary conductances}

\begin{figure}[H]
  \centering
  \includegraphics[width=0.75\textwidth]{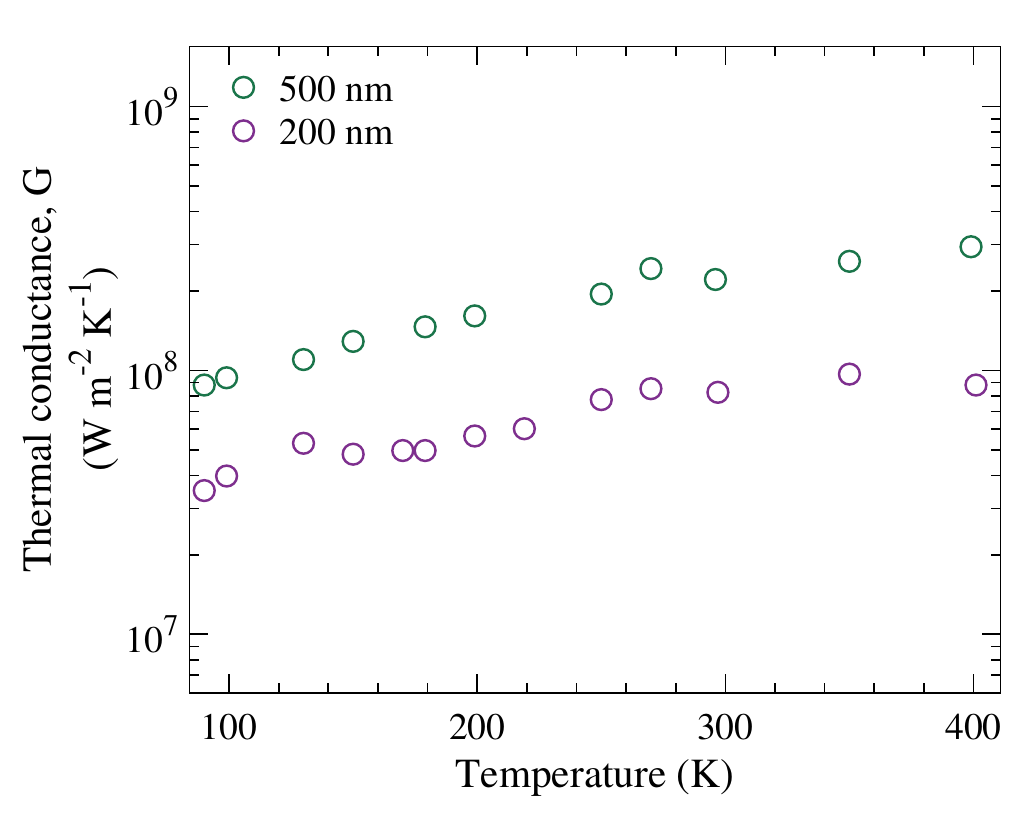}
\caption{Temperature-dependent thermal boundary conductance
at the Al/ScN interface for the 200\,nm (magenta) and
500\,nm (green) ScN films, extracted from TDTR measurements.}
  \label{fig:TBC}
\end{figure}

\section*{Comparison with reported thermal conductivities of ScN}

\begin{table}[H]
\centering
\caption{Comparison of reported room-temperature thermal conductivity values for ScN films and bulk-like ScN references.}
\label{tab:ScN_kappa_comparison}
\scriptsize
\setlength{\tabcolsep}{4pt}
\renewcommand{\arraystretch}{1.15}

\resizebox{\textwidth}{!}{%
\begin{tabular}{lllccc}
\hline
Source & Growth method & Substrate & $T_\mathrm{G}$ ($^\circ$C) & $d$ (nm) & $\kappa_\mathrm{exp}$ (W\,m$^{-1}$\,K$^{-1}$)\\
\hline
This work & PAMBE & Al$_2$O$_3$(0001) & 1000 & 85 & 12.3 \\
This work & PAMBE & Al$_2$O$_3$(0001) & 1000 & 200 & 13.8 \\
This work & PAMBE & Al$_2$O$_3$(0001) & 1000 & 500 & 24.6 \\
This work & PAMBE & Al$_2$O$_3$(0001) & 200--1000 & 120--190$^{f}$ & 1.5--10.3 \\
Tureson et al. \cite{tureson_reduction_2017} & DC-RMS & Al$_2$O$_3$(0001) & 950 & 130 & 11.0$^{b}$ \\
Burcea et al. \cite{burcea_influence_2022} & DC-RMS & Al$_2$O$_3$(0001) & 800 & $\sim$240 & 12.5 \\
Bouteiller et al. \cite{Bouteiller2025} & DC-RMS & Al$_2$O$_3$(0001) & 800 & 220 & $13\pm1^{e}$ \\
Kerdsongpanya et al. \cite{Kerdsongpanya2017} & DC-RMS & Al$_2$O$_3$(0001) & 400--700 & $\sim$200 & 5.4--10.5$^{a}$ \\
Saha et al. \cite{Saha2018} & DC-RMS & MgO(001) & 750 & $\sim$400$^{d}$ & 13.6 \\
Burmistrova et al. \cite{Burmistrova2013} & DC-RMS & MgO(001) & $830\pm20$ & 480--520 & 20.7 \\
More-Chevalier et al. \cite{more-chevalier_enhancing_2025} & DC-RMS & MgO(001) & 850 & $800\pm50$ & 10.1 / 2.9$^{c}$ \\
Rao et al. \cite{Rao2020} & PAMBE & MgO(001) & 600 & 450 & $\sim$12.5$^{g}$ \\
Uchiyama et al. \cite{uchiyama_phonon_2018} & HVPE & $m$-plane Al$_2$O$_3$ & -- & $4.0\times10^4$ & 36.4 \\
Al-Atabi et al. \cite{AlAtabi2020} & PVT & W(100) seed & 1900--2140 & $2.0\times10^6$ & $54\pm3$ \\
\hline
\end{tabular}%
}

\vspace{2pt}
\begin{minipage}{\textwidth}
\scriptsize
All values are total room-temperature thermal conductivities in W\,m$^{-1}$\,K$^{-1}$, except where noted. $^{a}$ Room-temperature TDTR measurements; phonon thermal conductivity obtained by subtracting the electronic contribution using the Wiedemann--Franz law. $^{b}$ The abstract of Ref.~\cite{tureson_reduction_2017} gives 10.5\,W\,m$^{-1}$\,K$^{-1}$ for the same film. $^{c}$ Domain-free film / film with twin domains. $^{d}$ Nominal film thickness as reported
in the structural characterization section of Ref.~\cite{Saha2018}. $^{e}$ Modulated thermoreflectance; the electronic contribution amounts to $\approx$23\,\%. $^{f}$ Growth-temperature series; the thickness decreases with increasing $T_\mathrm{G}$ (main text, Section~2.3). $^{g}$ Read from Fig.~5(a) of Ref.~\cite{Rao2020} at 300\,K (TDTR).
\end{minipage}
\end{table}

\end{document}